\documentclass[smallextended]{svjour3}
\makeatletter\def\makeheadbox{}\makeatother %
\date{} %
\smartqed

\usepackage[T1]{fontenc}            %
\usepackage[utf8]{inputenc}         %
\usepackage{microtype}              %
\usepackage[scaled=.8]{beramono}    %
\usepackage[abbreviations]{foreign} %
\usepackage[all]{nowidow}
\usepackage[
	colorlinks=true,
	allcolors=black
]{hyperref}
\hypersetup{
	pdftitle={What Are They Doing?! A Commit-Level Study of Hyperactive AI-Augmented Developers on GitHub},
	pdfkeywords={AI-augmented development, coding agents, GitHub mining, commit analysis, empirical software engineering}
}
\usepackage{booktabs}
\usepackage{graphicx}
\usepackage{xspace}
\usepackage[normalem]{ulem}       %
\usepackage[disable]{todonotes}
\usepackage[numbers]{natbib}
\usepackage{mathptmx}
\usepackage{comment}
\usepackage{multirow}
\usepackage{tabularx}
\usepackage{subcaption}
\usepackage[toc]{appendix}
\usepackage{tcolorbox}
\newtcolorbox{rqanswer}[1]{colback=gray!8, colframe=gray!60, boxrule=0.5pt, arc=2pt,
  left=4pt, right=4pt, top=3pt, bottom=3pt, fonttitle=\bfseries\small, title={Answer to #1}}

\urldef{\claudecodeattributionurl}\url{https://web.archive.org/web/20260507184459/https://code.claude.com/docs/en/settings#attribution-settings}
\newcommand{\datasetURL}{\url{https://doi.org/10.5281/zenodo.25485974}}

\begin{document}

\title{What Are They Doing?! A Commit-Level Study of Hyperactive AI-Augmented Developers on GitHub}
\titlerunning{What Are They Doing?! Hyperactive AI-Augmented Developers}

\author{Fabian Meerkötter \and
        Ragnar Mogk \and
        Georges Aaron Randrianaina \and
        Larissa Schmid \and
        Thomas Degueule \and
        Amir Molzam Sharifloo \and
        Shane McIntosh \and
        Mira Mezini \and
        Romain Robbes \and
        Martin Monperrus}

\authorrunning{F. Meerkötter et al.}

\institute{
  F. Meerkötter, R. Mogk, A. Molzam Sharifloo, M. Mezini \at
  Technical University of Darmstadt, Darmstadt, Germany
  \and
  G. A. Randrianaina, S. McIntosh \at
  University of Waterloo, Waterloo, Canada
  \and
  T. Degueule, R. Robbes \at
  Univ. Bordeaux, CNRS, Bordeaux INP, LaBRI, Talence, France
  \and
  L. Schmid, M. Monperrus \at
  KTH Royal Institute of Technology, Stockholm, Sweden \\
  \email{monperrus@kth.se}
}

\maketitle

\begin{abstract}
AI coding agents have enabled a new class of developers who commit code at volumes an order of magnitude above historical norms.
We present a longitudinal, commit-level study of nine such hyperactive AI-augmented developers on GitHub: 146,587 commits across 443 repositories, from September 2025 to April 2026.
We study temporal and spatial work patterns, coding agent harness usage, commit characteristics, and the quality of the resulting codebases.
We find that
(1) the cohort commits at night and on weekends, unlike the nine-to-five schedule of pre-agent developers, and the median developer touches 2.42 repositories per active day against 1.44 projects before agents;
(2) for the median developer, 60.1\% of commits carry no detectable harness signal, and Claude Code, the only harness that disclosed itself by default, is the most frequent signal for seven of the nine developers;
(3) the median developer's median commit changes 63 lines, three to four times the pre-agent median, and the median developer changes 12,283 lines per active day, 3.5 times the pre-agent maximum per week;
and (4) the median project doubles its code every 33 days, against every 42 months for mature pre-agent systems, and we detect no worsening of any quality metric.
For developers at this extreme, three commit-based measures of human work break: commit timestamps do not measure working time, commit trailers measure disclosure rather than agent use, and churn does not measure programming effort.
The dataset and analysis scripts are available at \datasetURL.
\end{abstract}


\section{Introduction}
\label{sec:intro}

AI coding agents such as Claude Code, Codex, Cursor, and GitHub Copilot entered mainstream software development in 2025.
Unlike earlier completion-style assistants, these agents plan, edit, test, and commit code with limited human intervention.
Recent work~\cite{Robbes2026} has explored the extent of adoption of such agents, reporting agent-assisted commits in 15.85\% to 22.60\% of 129k GitHub projects.
Moreover, measurable LLM-induced shifts have been observed in coding style, complexity, and maintainability across more than 20k repositories~\cite{Xu2026}.

A notable consequence of this transition is the emergence of a new class of developers whose commit volumes exceed historical norms by an order of magnitude.
Pre-agent baselines have been established by prior work.
Kolassa et al.~\cite{kolassa2013empirical} found that the most frequent GitHub committers average 28 commits per week.
Zhang et al.~\cite{zhang2024how} measure a median of 10.5 commits per month for paid developers in the Rust project.
Vasilescu et al.~\cite{Vasilescu2016sky} found that 95\% of developers contribute to no more than 1.5 projects per day.
The developers we study operate far outside these envelopes, showing exceptionally high commit frequencies or producing thousands of commits per month that span dozens of repositories, with a single developer reaching 19,188 commits in one month.
We call them \emph{hyperactive AI-augmented developers}.

While we are not the first to take note of the shift in development behavior, prior work has yet to explore what these hyperactive AI-augmented developers actually do.
Population-level studies~\cite{Robbes2026,Xu2026} quantify how many projects adopt agents, and pull-request-level studies~\cite{Alam2026,ogenrwot2026ai} characterize agent-authored contributions, but both aggregate away the individual.
The commit-level behavior of a hyperactive AI-augmented developer remains unstudied.
As such, the temporal rhythm at which these hyperactive developers operate, the agent harnesses that they rely on, the extent to which their work spans repositories, and the quality of what they commit are not well understood.

To that end, we present a longitudinal, commit-level study of hyperactive AI-augmented developers on GitHub.
Our goal is to check where our traditional assumptions on developer work break.
We curate a cohort of nine developers identified through public activity signals, heuristic agent detection, and manual verification.
We collect the public commits of the nine developers over a period of eight months (September 2025 to April 2026).
In that period, the cohort produced 146,587 commits that span 443 repositories.
Using these commits and their file-level detail, we address four research questions, answering each one with quantitative evidence:

\textbf{RQ1: How does the work of hyperactive developers unfold over time and across projects?}
Hyperactive developers keep committing at night and on weekends, as opposed to the nine-to-five schedule of pre-agent developers.
The median developer touches 2.42 repositories per active day, against 1.44 projects for pre-agent prolific developers~\cite{Vasilescu2016sky}.
One developer runs sessions of up to 62.5 hours, with a median of 24 seconds between commits.
For such developers, commit timestamps cannot be trusted to study human working time, and effort models built on them must be revised.

\textbf{RQ2: Which coding agent harnesses do hyperactive developers use, and for which tasks?}
For the median developer, 60.1\% of the commits carry no detectable harness signal, and so do almost all commits of two developers (steipete and teamchong) whose volumes are hard to imagine without agents.
Claude Code is the most frequent signal for seven of the nine developers, and the developers we reached out to confirmed this.
Commit trailers therefore measure disclosure, not agent use, and studies that count agent commits by trailers alone undercount agent work.

\textbf{RQ3: What is the structure of the commits produced by hyperactive AI-augmented developers?}
The median developer's median commit changes 63 lines across all file types, three to four times the pre-agent median of 15 to 24 lines.
The median developer changes 12,283 lines per active day, 3.5 times the pre-agent maximum per week, and less than a third of this churn is code.
For these developers, churn does not measure programming effort, and code review must scale to larger and more numerous commits than before.

\textbf{RQ4: Does the rapid, agent-driven construction of projects degrade the quality of the resulting codebases?}
We track with SonarQube snapshots the 55 projects of the cohort that each have one main author (over 90\% of commits by one cohort member, assisted by agents) and at least 10k lines of code besides HTML and CSS (\autoref{sec:dataset-quality}).
The median project doubles its code every 33 days, against every 42 months for mature pre-agent systems.
Yet we detect no worsening of any quality metric as code accumulates. Duplication is the only metric that leans towards degradation, worsening in 58\% of projects.
Managing architecture and duplication in agent-produced codebases is therefore an open research need.

To sum up, this paper makes three contributions:
\begin{itemize}
  \item A curated dataset of nine hyperactive AI-augmented developers observed over eight months, capturing the zeitgeist of agentic coding in early 2026. The open science package contains the dataset, the analysis scripts, the protocols, the per-commit file-level detail and is publicly available at \datasetURL.
  \item An empirical study of 146,587 commits that addresses four research questions about agentic coding in 2026, covering work patterns, agent harness usage, commit characteristics, and project-level code quality.
  \item Actionable implications for SE researchers mining AI adoption on code-hosting platforms, as well as for agent harness developers.
\end{itemize}

\section{Pre-Agent Software Development} \label{sec:baseline}

\subsection{Developer Behavior.}

To understand what the traditional activity of developers looked like before coding agents, we collect the activity metrics described in the literature, including number of commits, commit size, activity schedule, activity duration, and activity across projects. By design, we cover data collected before 2024, with some studies including data from 2024 partially.

\paragraph{Commit frequency of active developers.}
Kolassa et al.~\cite{kolassa2013empirical} find that the median commit interval is 13.78 hours for 50\% of committers, which gives a frequency of at least 1.74 commits per day for these committers. Committers in the 0-10 percentile of commit frequency display an average of 28.07 commits per week and 4.01 per day. They also find an average of 3.2 days between commits, or 0.312 commits per day.
Zhang et al.~\cite{zhang2024how} also look at commit data and find a median of 4.4 commits per month for volunteers and 10.5 for paid core developers contributing to the Rust project, with a maximum of around 40 commits per month (1.3 commits per day).
Vasilescu et al.~\cite{Vasilescu2016sky} collected a dataset of "prolific" developers that were active for at least 5 years and contributed at least 500 commits across at least 10 different repositories. They found a mean of 23.89 commits per week (3.41 per day), and a median of 15 (2.14 per day).
Stray et al.~\cite{stray2026copilot} analyze 2 years of commit data from a single Norwegian public-sector agile company, covering 26,317 non-merge commits by 39 developers over 105 weeks, yielding an average of 6.43 commits per week, or 0.92 commits per day.
Milewicz et al.~\cite{milewicz2019characterizing} look into development behavior within scientific software projects, and find that active contributors spend 1.37 years on average working on a project, and create 116 commits during that time, or around 0.23 commits per day.
GitClear publishes an extensive report of the commit-frequency distribution between 2020 and 2024~\cite{gitclear2024git}, drawn from public GitHub profiles that recorded between 100 and 20,000 commits in at least one year.
GitClear reports that a "median software developer" (who commits at least once per working day) averages "1.73 commits per working day", that a "median career developer" reaches "2.8 commits per working day", and that senior developers reach a median of 1,563 commits per year (6.5 per working day), with the 99th percentile committing significantly more (all: 17.9 per day; career: 19.6; senior: 29.9).

\paragraph{Commit size.}
The amount of lines changed per commit was investigated by Riehle et al.~\cite{riehle2012developer}, Zhang et al.~\cite{zhang2024how}, and Zhang et al.~\cite{zhang2024workrhythms}, who found a median of around 20 LoC per commit, a median of 15-16 LoC for peripheral and 23 LoC for core developers per commit, and around 500 lines changed per week on average, respectively, with a maximum of around 3.5k lines changed per week.
Kolassa et al.~\cite{kolassa2013model} model the commit size distribution of open source and find a long-tailed distribution with a median of 16 and a mean of 465.7 lines per commit, where larger projects tend to have smaller commits.
Vasilescu et al.~\cite{Vasilescu2016sky} provide week-level statistics for a set of prolific developers and find a median of 635 lines of code added and 247 removed per week.
Sadowski et al.~\cite{sadowski2018modern} investigated reviewed code changes at Google, where every commit receives a code review, and found the median number of modified lines per change to be 24.

\paragraph{Work schedules.}
Karyotakis et al.~\cite{Karyotakis2026}, Xia et al.~\cite{xia2022exploring}, and Zhang et al.~\cite{zhang2024workrhythms} all find that most developers follow a nine-to-five schedule, but that a substantial minority extend their hours into nights and weekends.
Karyotakis et al.~\cite{Karyotakis2026} find the share of commits within 10:00--17:59 falling from 60.9\% in 2015 to 55.6\% in 2024, night commits (22:00--06:59) rising from 14.3\% to 17.2\%, Saturday commits from 5.5\% to 6.7\%, and the weekday distribution otherwise stable.
Xia et al.~\cite{xia2022exploring} report the same shape for non-commit activity, with contributors starting around 9:00, peaking at 10:00 and 17:00, and dipping between 12:00 and 14:00.
Zhang et al.~\cite{zhang2024workrhythms} cluster 1.5\,m commits from 110 organizations into four rhythms: 64\% nine-to-five, 3\% flex, 25\% overnight, and 7\% week-night and weekend work.
Claes et al.~\cite{claes2018night} supply the closest comparison for prolific developers, with two thirds of the top 10\% of committers in office-hour clusters and one third in an evening/weekend cluster, and 60\% of commits inside a derived eight-hour window whose median runs 10:00--18:00.
Only Meyer et al.~\cite{meyer2017worklife} report durations: an 8.4\,h workday span against just 4.3\,h of active input time.
The population filters in these studies are moderate rather than extreme, at the top 10-20\% of committers or contributors, so developers at the far tail of the distribution are not covered in detail.

\paragraph{Multitasking across repositories.}
Multitasking behavior of developers is also investigated by Vasilescu et al.~\cite{Vasilescu2016sky}, who study prolific open-source developers and find that 37\% of developer-weeks involve contributing to multiple projects, that 95\% of developers contribute to no more than 1.5 projects per day on average, and that 98\% contribute to multiple projects in a day at least once.

Averaged over multi-project weeks only, they report 2.57 projects per week; averaged over active days only, they report a mean of 1.44 and a median of 1.33 projects per day, with a typical week spanning about 4 active days. Kohl et al.~\cite{kohl2020multitasking} reproduce this on a general industry population and find 2.41 projects per week and 1.49 per active day, again over multi-project weeks. Sarker et al.~\cite{sarker2019developer}, tracing prolific developers over all developer-weeks including those with zero project commits, find a lower 1.64 projects per week and 1.11 per active day.
Counting repositories rather than projects, Vasilescu et al.~\cite{Vasilescu2016sky} report a mean of 3.7 repositories per week (median 3, maximum 18).

\paragraph{Summary.}
We give an overview of the metrics and ranges that form our baseline in \autoref{tab:baseline}.

\begin{table}[tbp]
\caption{Pre-2024 behavior \& activity of an average developer}
\label{tab:baseline}
\centering
\scriptsize
\setlength{\tabcolsep}{6pt}
\renewcommand{\arraystretch}{1.4}
\begin{tabularx}{\textwidth}{p{10.5em} >{\raggedright\arraybackslash}X >{\raggedright\arraybackslash}X}
\toprule
Metric & Average Developer & Prolific Developer \\
\midrule
Commit frequency & 0.312 commits/day (mean), 1.74 commits/day (averaged median)~\cite{kolassa2013empirical}; 0.92 commits/day~\cite{stray2026copilot}; 0.23 commits/day~\cite{milewicz2019characterizing}; 0.15 (volunteers), 0.35 (paid core) commits/day (median)~\cite{zhang2024how}; 1.73-2.8 commits/working day~\cite{gitclear2024git}& 4.01 commits/day~\cite{kolassa2013empirical}; up to 1.3 commits/day~\cite{zhang2024how}; 3.41 commits/day (average), 2.14 commits/day (median)~\cite{Vasilescu2016sky}; 6.5 commits/working day~\cite{gitclear2024git}\textsuperscript{a} \\
\midrule
Projects per active day\textsuperscript{b} & $\geq$~1.49/day (mean)~\cite{kohl2020multitasking} & $\geq$~1.44/day (mean), $\geq$~1.33/day (median)~\cite{Vasilescu2016sky}; 1.11/day (mean)~\cite{sarker2019developer} \\
\midrule
Commit size\textsuperscript{c} & 20 LoC (median)~\cite{riehle2012developer}; 15-16 (median, peripheral developers)~\cite{zhang2024how}; 16 (median), 465.7 (mean)~\cite{kolassa2013model}; 24 (reviewed change size, median)~\cite{sadowski2018modern}; 500 lines changed/week~\cite{zhang2024workrhythms} & 23 LoC (median, core developers)~\cite{zhang2024how}; 3.5k lines changed/week~\cite{zhang2024workrhythms}; 635 LoC added, 247 removed/week (median)~\cite{Vasilescu2016sky} \\
\midrule
Work schedules & 60.9\% (2015) to 55.6\% (2024) of commits in 10:00--17:59$^{d}$~\cite{Karyotakis2026}; 8.4~h span, 4.3~h active input time~\cite{meyer2017worklife} & 66\% office-hours, 34\% evening/weekend (top 10\%), 60\% of commits in an 8~h window, median 10:00--18:00$^{e}$~\cite{claes2018night}; 9:00 start, peaks at 10:00 and 17:00, 12:00--14:00 dip (top 20\%, non-commit activity)$^{f}$~\cite{xia2022exploring}; 64\% 9-to-5, 25\% overnight (top 12.5\%)~\cite{zhang2024workrhythms} \\
\bottomrule
\end{tabularx}

\smallskip
\begin{minipage}{\textwidth}
\scriptsize
\textsuperscript{a}~The 99th percentile commits significantly more~\cite{gitclear2024git}.\\
\textsuperscript{b}~Multi-project work occurs in only 37\% of developer-weeks, and even then a developer averages 1.44 projects per active day~\cite{Vasilescu2016sky}.\\
\textsuperscript{c}~The distribution is long-tailed, and larger projects tend to have smaller commits~\cite{kolassa2013model}.\\
\textsuperscript{d}~Remaining figures are older: Xia et al.\ use 2020 data, Zhang et al.\ 2019, Claes et al.\ pre-2018.\\
\textsuperscript{e}~The window is each contributor's densest 8~h, re-anchored for timezone inference~\cite{claes2018night}.\\
\textsuperscript{f}~Top 20\% by activity (${\approx}$90\% of all activity)~\cite{xia2022exploring}.\\
\end{minipage}
\end{table}

\subsection{Growth and quality of software projects}
\paragraph{Long-term growth rates.}
Hatton, Spinellis and van~Genuchten measured the size evolution of
more than 4{,}000 software systems and found a compound annual growth
rate between 1.20 and 1.22, that is, a doubling of size roughly every
42 months \cite{hatton2017growth}. At the level of the ecosystem
rather than the project, Rousseau et al.~\cite{rousseau2019growth} tracked the Software
Heritage archive and found that the production of original commits
doubles every 30 months and of original source files every 22 months.

\paragraph{Function and file sizes.}
Zhang et al.~\cite{zhang2009eclipse} measure the size of the 6{,}729 to 10{,}593 source files of three
Eclipse releases, in lines excluding blanks and comments: the median file has 51 to 54 lines, the largest
4{,}886 to 5{,}228, and 1.13\% of the Eclipse~3.0 files exceed 1{,}024 lines.
Chowdhury et al.~\cite{chowdhury2022method} study about 785{,}000 methods of 49 open-source Java projects:
weighted by size, 70\% of method code is in methods of at most 24 lines and 90\% in methods of at most 63 lines.

\paragraph{Issue density.}
SonarSource publishes the State of Code series
\cite{sonar2025stateofcode}, derived from SonarQube Cloud analyses of
7.9 billion lines of code written by 970{,}000 developers in 40{,}000
organizations between July and December 2024, in seven languages
(Java, JavaScript, TypeScript, Python, C\#, C++ and PHP). Across
445~million issues, they report about 2{,}100 bugs, 1{,}200 security
issues (vulnerabilities and hotspots) and 53{,}000 code smells per
million lines of code; code smells are about 16 times more numerous
than all other issue types combined. They also report
all-issue densities per language, from about 20{,}000 per million
lines in Python to 93{,}000 in JavaScript.

\section{Dataset Construction}
\label{sec:dataset}

This section describes how we built the dataset of hyperactive AI-augmented developers.
This dataset underpins all subsequent analyses.
The complete dataset, collection and analysis scripts, per-developer analysis notes, and documented false positives are publicly available at \datasetURL.

\subsection{Developer Identification and Selection}
\label{sec:dataset-identification}

There is no public registry of hyperactive AI-augmented developers, and commit volume alone is an unreliable indicator of agent usage (Section~\ref{sec:dataset-agents}).
We therefore identify candidates from five complementary public sources: (1)~AI-coding conversations on X/Twitter, where practitioners openly discuss their agentic workflows; (2)~GitHub search queries targeting repositories and users associated with autonomous coding agents (\eg a commit search for the \texttt{noreply@anthropic.com} co-author address);
(3)~public activity aggregators, namely Gitista\footnote{\url{https://gitista.com/}} and committers.top\footnote{\url{https://committers.top/}}; and (4)~the claudecount.com leaderboard of Claude Code usage\footnote{\url{https://www.claudecount.com}}, cross-referenced with the corresponding GitHub profiles.

Selection from this candidate pool was a qualitative curation process carried out by a team of software engineering researchers. 
The inclusion workflow has four steps.
First, \emph{initial screening} uses public activity signals and commit-volume queries to retain unusually active developers who may be using AI coding tools.
Second, \emph{heuristic agent detection} inspects each candidate's commits with the \texttt{agent-mining} heuristics~\cite{Robbes2026} (Section~\ref{sec:dataset-agents}), covering co-author trailers, agent-related commit message patterns, and agent-specific files or configuration traces.
Third, \emph{manual repository and commit review}: we read repository contents, inspect commit histories, and examine commit messages, temporal activity patterns, and bursts of work across repositories.
Fourth, \emph{expert judgment}: when explicit agent traces are absent or incomplete, researchers decide on the overall pattern of evidence, including message style, cadence, sustained commit frequency, and repository-level context.

The dataset is thus deliberately \emph{curated rather than mechanically filtered}.
Explicit agent signals strengthen the evidence for inclusion but are not required: some developers leave strong machine-readable traces, while others are included because expert review indicates that their working style is consistent with AI-augmented software engineering.
For transparency, candidates that looked agent-supported at first sight but did not survive manual inspection are documented as false positives in the repository (\eg a Homebrew maintainer whose high commit volume results from routine, partially automated workflows).
The final cohort consists of nine developers, listed in Table~\ref{tab:devs} and profiled in Section~\ref{sec:dataset-profiles}.

\subsection{Data Collection}
\label{sec:dataset-collection}

For each developer, we enumerate the repositories they committed to in the 90 days preceding collection via the GitHub GraphQL API, and refresh this list as collection proceeds.
Each enumeration query returns at most 100 repositories, a per-query API limit we did not paginate; the queries for \texttt{Dicklesworthstone} and \texttt{clubanderson} reach it. Because the list is refreshed each collection month, a developer's repositories over the whole window can exceed 100 (Table~\ref{tab:devs}).
Across the whole cohort, we collect commits from 455 distinct repository names, which correspond to 443 repositories after case folding and after merging names of repositories that were renamed or transferred during the window (\eg \texttt{steipete/Peekaboo} became \texttt{openclaw/Peekaboo}).

We then collect every commit authored by each developer in the enumerated repositories over an eight-month observation window, from 2025-09-01 to 2026-04-30, using the GitHub REST API.
Over the window, the GitHub API reports 151,421 commits for the cohort, and the analyzed dataset has 146,587 unique commits (96.8\%).
The difference has two causes.
First, 353 commits are retrieved twice, mostly from a third-party fork of the developer's repository (\eg \texttt{ruvnet/ruvector} and \texttt{subnirvake/vector-sh}), and we count them once.
Second, the 4,481 commits that were not retrieved are concentrated on the two developers with the highest peak volumes (Dicklesworthstone and ruvnet), where API rate limits limited us; the dataset records both counts so that analyses can distinguish reported activity from sampled activity.
Aggregate activity reaches 3,073 commits on the peak day (2026-03-22).
The commit-structure and code-quality analyses (RQ3 and RQ4) use the six-month window from 2025-11-01 to 2026-04-30, covering 143,996 commits.
The preceding September and October hold a further 2,591 commits (1.8\%), but were excluded since there were not enough active projects during that time to allow cohort-level coverage.

Finally, we fetch per-commit file-level details (the list of changed files with additions and deletions) for every sampled commit via the GitHub REST API and store them one file per commit.
This cache enables the file-based agent detection signals and the commit-level analyses of RQ3 without repeated API calls.
The API dates are UTC; to place commits on a local clock we read each commit's Git author date, which keeps the author's UTC offset, from a bare clone of the repository and match it by SHA.
This covers 145,816 of the 146,587 analyzed commits (99.5\%).

\subsection{Agent Detection}
\label{sec:dataset-agents}

We attribute commits to coding agent harnesses using the \texttt{agent-mining} heuristics library~\cite{Robbes2026}.
The library ships machine-readable descriptors for more than 40 coding agents; each descriptor encodes three families of commit-level signals: (1) author names, author email addresses, and co-author trailers (\eg \texttt{Co-authored-by: Claude <noreply@anthropic.com>}), which several harnesses append by default; (2) commit message prefixes and patterns (\eg branch or message prefixes such as \texttt{claude/}); and (3) harness-specific files touched by the commit, such as \texttt{CLAUDE.md}, \texttt{.claude/}, \texttt{.cursor/}, or \texttt{copilot-instructions.md}.
We add commit trailers that the library does not cover: \texttt{Amp-Thread-ID} for Amp, \texttt{Tool: codex} for Codex, \texttt{Agent-Logs-Url} for the GitHub Copilot coding agent, \texttt{Assisted-by} for Pi, and the \texttt{Executed-by} trailer and agent role names of Gas Town.
A commit is attributed to a harness when it matches at least one signal in that harness's descriptor; commits may match several harnesses, and commits matching none are classified as unattributed.

\subsection{Code Quality}
\label{sec:dataset-quality}
\paragraph{Dataset.}
Starting from the commit dataset, we collect all the repositories that were committed to. We then apply a first filter, and select those primarily authored by the considered developer, \ie  with more than 90\% of commits from our identified users (these being at least 50 commits), \ie solo-developed projects.
We run SonarQube Community Edition v10.3 on snapshots of each of
these projects, once per distinct commit date on the default branch (at the latest commit of that day), yielding a median of 40 snapshots over 96 days per project (\autoref{tab:corpus-context}), to collect metrics concerning code quality, code complexity, and code duplication.\footnote{We encountered a technical limitation for code smells: SonarQube did not run Clippy, Rust's code quality analyzer as intended, as it requires compiling the code and its dependencies; we had to run it separately, and we did not succeed for all projects or snapshots.}
The additional information from SonarQube allows us to define a second filter. We exclude projects with primarily HTML and CSS content, where the notion of quality is less clear: we keep projects with at least 10{,}000 lines of code excluding HTML/CSS and at most 10\% HTML/CSS.

Table \ref{tab:corpus-context} summarizes the final corpus for this RQ, with 55 projects. The median observation span is 96 days, ranging from 50 to 219 days. To study the evolution of quality over time, we further select projects for which we have at least 8 snapshots, 50 days between the first and the last snapshot, and whose cumulative lines-added counter at least doubles during observation (48 projects; 42 for code smells, as for 6 projects we could not compile and run Clippy on enough snapshots).

\begin{table}[tbp]
\centering
\begin{tabular}{l r r r r r}
\hline
 & Min & p25 & Median & p75 & Max \\
\hline
Observation span (days) & 50 & 76 & 96 & 133 & 219 \\
Snapshots per project & 7 & 25 & 40 & 57 & 92 \\
Size at first observation (k lines) & 0.1 & 4.2 & 11.5 & 23.3 & 442 \\
Size at last observation (k lines) & 11 & 29 & 91 & 183 & 854 \\
Code growth during observation ($\times$) & 1.0 & 2.8 & 7.3 & 23.0 & 2038 \\
\hline
\end{tabular}
\caption{Per-project characteristics for the 55-project dataset. Sizes are non-comment lines of code (NCLOC).}
\label{tab:corpus-context}
\end{table}

\subsection{Developer Profiles}
\label{sec:dataset-profiles}

Table~\ref{tab:devs} summarizes cohort coverage; per-developer analysis notes are shipped with the dataset (\texttt{<handle>.md} files in the repository).
The cohort is intentionally diverse in volume, breadth, and visibility.
\textbf{Dicklesworthstone} is the most prolific developer (71,312 commits across 114 repositories, 75.1\% agent-attributed); they build agentic tooling and publicly report running around 20 Claude Max subscriptions in parallel.
\textbf{steipete} is the creator of Clawdbot/OpenClaw and is highly visible on social media discussing AI coding (35,192 commits, 94 repositories).
\textbf{teamchong} shows a burst-and-collapse trajectory, peaking at 3,147 commits in December 2025 and never approaching that volume again in the following months; their series is the only one in the cohort with a shrinking fitted trend.
\textbf{ruvnet} is an independent consultant building software with agents (87.5\% agent-attributed commits, the highest rate in the cohort), whose repositories reached the top of GitHub trending.
\textbf{obra} is using AI to bootstrap a new company (47.1\% agent-attributed).
\textbf{mavam} is a CEO working on data pipelines for security operations.
\textbf{philipp-spiess} is an open-source contributor and self-described vibe-coder with a late adoption spike starting January 2026.
\textbf{clubanderson} is a veteran enterprise software architect and the solo maintainer of the KubeStellar console, a multi-cluster Kubernetes management tool; they write publicly about engineering their codebase so that coding agents can help maintain it, and their commit output ramps up sharply from January 2026.
\textbf{steveyegge} is a 40-year industry veteran of Amazon, Google, Grab, and Sourcegraph, and the creator of Gas Town, an open-source orchestration system that coordinates 20--30 parallel coding agents on top of their Beads work-tracking ledger; their tracked repositories are almost exclusively the Gas Town ecosystem, and their public activity peaks in December 2025 before declining as they move their main project to a private repository.

\begin{table}[tbp]
\caption{Developer coverage summary (Sep 2025 -- Apr 2026). Repos counts the repositories in which the developer has at least one commit in the window, after case folding and rename merging; four repositories have commits by two developers, so the column sums to 447 for the 443 distinct repositories. Commits are counted once per developer by SHA; agent shares are the share of those commits with at least one harness signal (\autoref{sec:dataset-agents}).}
\label{tab:devs}
\centering
\begin{tabular}{lrrrrr}
\toprule
Developer & Repos & Commits & Active days & Agent \% & Top agent \\
\midrule
Dicklesworthstone & 114 & 71,312 & 188 & 75.1 & Claude Code \\
steipete          &  94 & 35,192 & 190 &  2.8 & Codex \\
steveyegge        &   6 &  9,364 & 142 & 53.9 & Claude Code \\
clubanderson      &  78 &   8,625 & 157 & 29.4 & Claude Code \\
teamchong         &  20 &   7,204 & 141 &  0.7 & Claude Code \\
ruvnet            &  31 &   5,942 & 169 & 87.5 & Claude Code \\
obra              &  53 &   4,803 & 171 & 47.1 & Claude Code \\
mavam             &  31 &   3,231 & 202 & 39.9 & Claude Code \\
philipp-spiess    &  20 &     914 &  89 &  4.2 & Codex \\
\bottomrule
\end{tabular}
\end{table}

\section{Research Questions}
\label{sec:rqs}

\subsection*{RQ1: \emph{How does the work of hyperactive developers unfold over time and across projects?}}

The clearest public-facing sign of these hyperactive developers doing novel things is their development activity, \ie, the number of commits produced over a time span, which appears to sit well above historical norms. But volume alone does not say whether that pace is sustained, when during the day it happens, or how far it spreads across projects.
Additionally, prior work suggests that developers multitask across projects, but that excessive multitasking may negatively affect productivity~\cite{Vasilescu2016sky}.
AI-augmentation may facilitate extensive multitasking through autonomous agents and higher-level interaction interfaces that require less project-specific focus, reducing the cost of switching between repositories.

Per prior work, we study commit timestamps~\cite{Karyotakis2026,claes2018night} and session segmentation~\cite{Mozannar2024when}.
We measure three aspects per developer. These are
(i) \emph{volume and rhythm}, covering commits per active day, weekly commit trajectories with a fitted trend, and the distribution of commits over weekdays and hours,
(ii) \emph{bursts and collapses}: episodes of elevated activity, spans during which the commit rate stays above the developer's own median, measured at weekly, bi-weekly, and monthly resolution, and the largest drops in weekly volume,
and (iii) \emph{dispersion across repositories}: the number of actively maintained repositories per week, how evenly a week's commits divide over the repositories worked in it, as a Gini coefficient, and the number of repository switches per day and per session, where sessions are segmented by a 30-minute inactivity threshold~\cite{Mozannar2024when}.

\subsection*{RQ2: \emph{Which coding agent harnesses do hyperactive developers use, and for which tasks?}}

Although all of these developers are AI-augmented in some way, there is a large and growing number of \emph{coding agent harnesses} out there, which serve as the main interface between developer and LLM, such as Claude Code, Codex, GitHub Copilot, or Pi. Analysing their overall popularity and which tasks they tend to be used furthers our understanding of these tools and their role in the AI-augmented workflow.
Mining studies also estimate agent adoption from commit-level traces, such as the co-author trailers that some harnesses append by default~\cite{Robbes2026b}.
Whether these traces measure agent use or only its disclosure determines how far such estimates can be trusted.
We analyze commits made by these developers, in search of \emph{agent signals}, which we define as observable evidence linking a commit to a specific agent harness. To achieve this, we use a number of conditions that consider the commit message and commit contents. From this, we deduce several measures. These are
(i)~\textbf{harness rate}, the number and proportion of commits per time frame containing a harness signal, computed for all harnesses together and for each harness separately,
(ii)~\textbf{harness diversity}, the distribution of distinct agent harnesses per developer,
and (iii)~ \textbf{harness-switch event}, changes in the dominant harness used by a developer and repository over time.
Some harnesses append attribution metadata by default (e.g., Claude Code or Codex \texttt{Co-Authored-By} trailers), while others leave little to no commit-level traces. Consequently, the absence of a detectable signal does not imply the absence of agent (harness) usage~\cite{Robbes2026b}. Still, the detected harness signals indicate harnesses used by each developer, which tasks are done through which harness, and how frequently developers change their harness, and their absence shows how much agent work remains invisible to trace-based detection.

Additionally, we study the task  attached to many commits (e.g., \texttt{feat}, \texttt{fix}, \texttt{docs}), following the Conventional Commits specification,\footnote{\url{https://www.conventionalcommits.org/en/v1.0.0/}} since AI-augmented commits tend to follow these conventions~\cite{Robbes2026}.

\subsection*{RQ3: \emph{What is the structure of the commits produced by hyperactive AI-augmented developers?}}

High commit volumes can strain human oversight and may affect the structure of the resulting commits.
Thus, we study the characteristics of the commits produced by these hyperactive developers.
We characterize each commit along two observable dimensions, those being
(i) \textbf{breadth}, the number of files touched and the number of distinct top-level directories they span,
and (ii) \textbf{size}, the number of non-comment lines of code (NCLOC) added and removed, \ie the churn.

To further qualify it, we assign each changed file to exactly one of six categories, by analyzing its path and extension. The categories are \emph{code}, \emph{tests},
\emph{documentation}, \emph{configuration}, \emph{data}, and the residual \emph{others} category.
If a commit has multiple labels, it is considered tangled, which is considered harmful.
Lower is better: a commit that mixes several concerns (a tangled change) obscures the history and biases the analyses that mine it~\cite{herzig2013impact}.
These measures indicate the general shape of commits and their variance in this regard, and whether churn still measures programming effort.

\subsection*{RQ4: \emph{Does agent-driven construction of projects degrade the quality of the resulting codebases?}}

High commit volumes may affect the
maintainability of the resulting code. He~et~al.~\cite{he2025speed} report that
AI-assisted contributions can buy short-term velocity at the cost of long-term
maintainability and accumulating complexity, and Xu~et~al.~\cite{Xu2026} document
measurable LLM-induced shifts in complexity and maintainability
across thousands of repositories. Agents also let projects grow much faster than the pre-agent doubling every 42 months~\cite{hatton2017growth}. We want to know whether these findings can be reproduced with our dataset of hyperactive developers.

We analyze code quality at a repository level, using SonarQube Community Edition to analyze snapshots of a filtered subset of repositories (\autoref{tab:corpus-context}) and collecting metrics concerning (i) code growth, covering LoC, number and size of files, and the number and size of functions, (ii) code smells, (iii) technical debt, (iv) cognitive complexity, and (v) code duplication density.
We study the evolution of code quality as code \emph{accumulates}: for each project of the 48 that qualify (\autoref{sec:dataset-quality}), we estimate the slope of each quality measure against the logarithm of the cumulative lines-added counter reported by SonarQube's git integration. All of our metrics are ``lower is better,'' so a positive slope always means worsening.
We estimate each slope with the Theil--Sen
estimator~\cite{theil1950,sen1968}, the median of the pairwise slopes
between all snapshot pairs, as it makes no distributional assumptions,
tolerates up to roughly 29\% arbitrary outliers per
project~\cite{rousseeuw1987}, and behaves well for projects with few and
irregularly spaced points.
The unit of analysis is the project, so each metric has a median slope
across projects with a confidence interval, and a share of projects with a
worsening (positive) slope. The confidence interval is the exact,
distribution-free order-statistic interval for the median (sign-test
inversion~\cite{hollander1973}): the $k$-th smallest and $k$-th largest of
the $n$ project slopes, with $k$ chosen so that coverage is at least 95\%
(97\% at $n=48$, 96\% at $n=42$). A metric is \emph{worsening} if the median's confidence
interval lies entirely above zero, \emph{improving} if entirely below, and shows no trend otherwise.
The interval treats projects as independent, but 41 of the 55 projects belong to
\texttt{Dicklesworthstone}, so it is narrower than the evidence warrants.
Since most of the code produced by these AI-augmented developers is generated by models using agent harnesses, this reveals how code quality is influenced by this workflow per repository.

\section{Experimental Results}
\label{sec:results}

\subsection{RQ1: Temporal and Spatial Work Patterns}
\label{sec:rq1-results}

High volume is reached in structurally different ways: size, frequency, bursts. Developers differ in
whether their pace is sustained, in when during the day they commit, and in how
far their work spreads across projects.

\subsubsection{Volume and daily rhythm}

\begin{figure}[tbp]
  \centering
  \includegraphics[width=.62\linewidth]{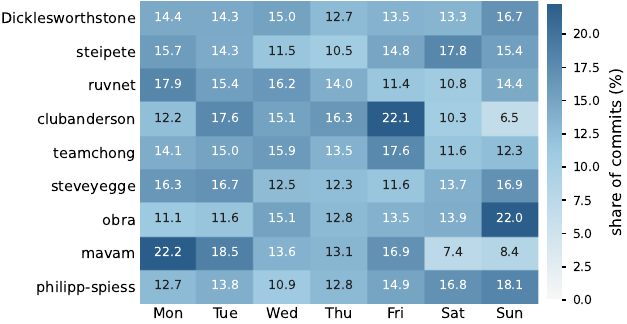}
  \caption{Share of each developer's commits per weekday (UTC).}
  \label{fig:rq1-weekday-profile}
\end{figure}

\begin{figure}[tbp]
  \centering
  \includegraphics[width=.85\linewidth]{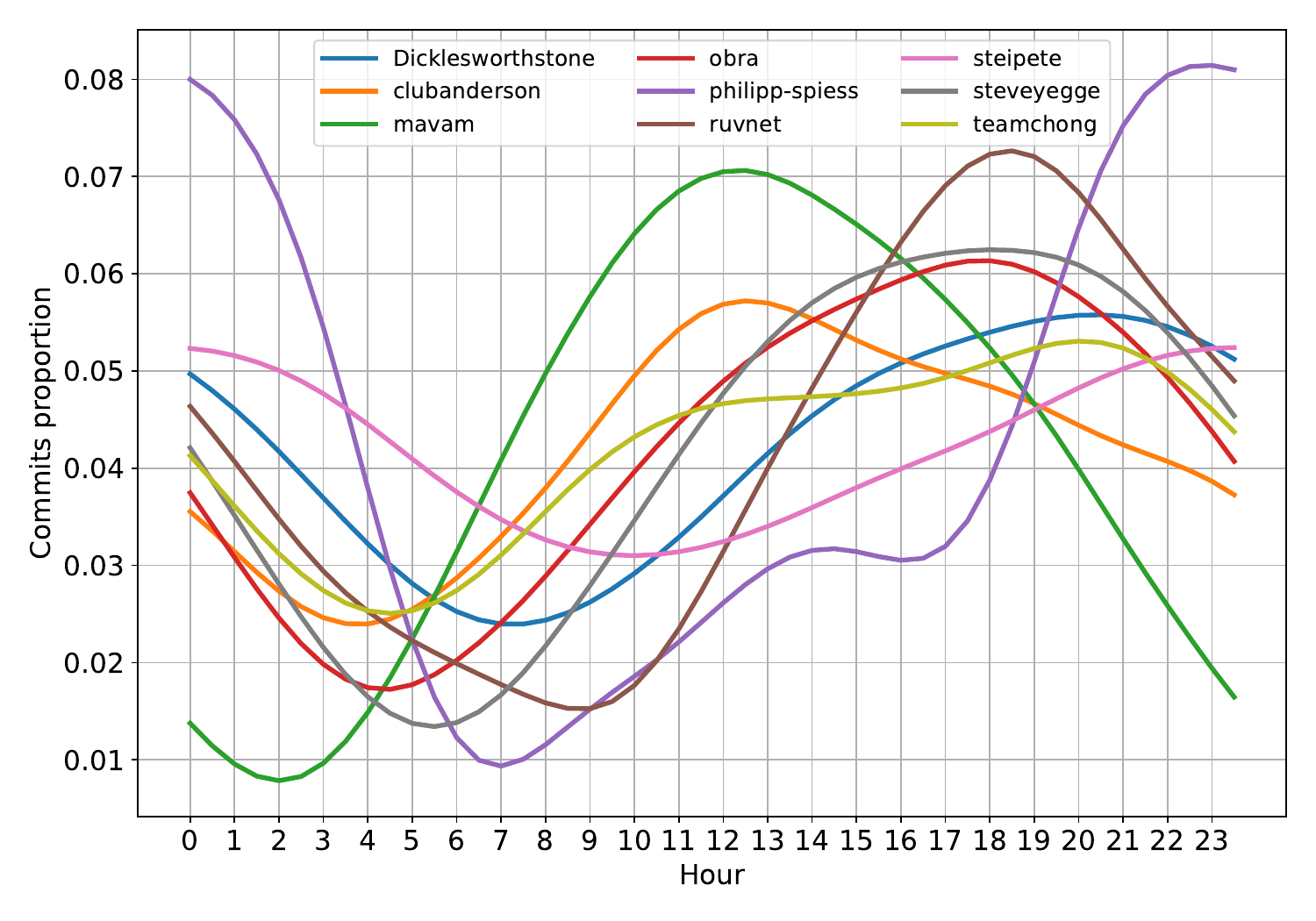}
  \caption{LOWESS-smoothed curves of the share of commits per hour of the day for
    each developer. }
  \label{fig:intra-day}
\end{figure}

\textbf{Rhythm measures.} We extract the weekday and the hour from each commit date and aggregate commits
per developer. Hours, and the office-hour, night and weekend shares reported below, are in the author's local time, taken from
the UTC offset of the Git author date (145,816 of 146,587 commits); the weekday profile
(\autoref{fig:rq1-weekday-profile}) and the Weekend column of \autoref{tab:rq1-shape} use the commit's UTC day. Hourly activity is normalized per developer by that developer's
own commit total, and the resulting curves are LOWESS-smoothed to separate
high-frequency variation from the underlying daily rhythm. Table~\ref{tab:rq1-shape} reports the resulting measures, and
\autoref{fig:intra-day} shows the smoothed curves in local time.

\begin{table*}[tbp]
  \caption{Activity rhythm and repository dispersion by developer, with the
    fitted commit trend. Weekend is the share of commits on a Saturday or Sunday UTC day. Repos/day covers one UTC day, the other repository
    columns cover ISO calendar weeks. Repos/wk counts repositories with at
    least two commits in the week; the median column is taken per developer.}
  \label{tab:rq1-shape}
  \centering
  \scriptsize
  \setlength{\tabcolsep}{1pt}
  \newsavebox{\rqoneshapebox}
  \newlength{\rqoneshapewd}
  \begin{lrbox}{\rqoneshapebox}
  \begin{tabular}{lrrrrrrrr}
    \toprule
    & \multicolumn{2}{c}{Rhythm} & \multicolumn{5}{c}{Repository dispersion} & \multicolumn{1}{c}{Trend} \\
    \cmidrule(lr){2-3}\cmidrule(lr){4-8}\cmidrule(lr){9-9}
    Developer
      & \multicolumn{1}{c}{Densest 8\,h}
      & \multicolumn{1}{c}{Weekend}
      & \multicolumn{1}{c}{Repos/wk}
      & \multicolumn{1}{c}{Repos/wk}
      & \multicolumn{1}{c}{Repos/day}
      & \multicolumn{1}{c}{Gini}
      & \multicolumn{1}{c}{Switch/day}
      & \multicolumn{1}{c}{Slope} \\
      & \multicolumn{1}{c}{(\% commits)}
      & \multicolumn{1}{c}{(\% commits)}
      & \multicolumn{1}{c}{(mean)}
      & \multicolumn{1}{c}{(median)}
      & \multicolumn{1}{c}{(mean)}
      & \multicolumn{1}{c}{(median)}
      & \multicolumn{1}{c}{(median)}
      & \multicolumn{1}{c}{(\%/mo)} \\
    \midrule
    Dicklesworthstone & 46.8 & 30.1 & 31.14 & 34.0 & 18.28 & 0.701 & 168.5 & $+35\,\uparrow$ \\
    steipete          & 42.3 & 33.8 & 12.16 &  9.5 &  5.83 & 0.781 & 18 & $+23\,\uparrow$ \\
    steveyegge        & 49.9 & 33.6 &  1.75 &  2.0 &  1.82 & 0.098 &  8.5 & $+0\,\rightarrow$ \\
    clubanderson      & 47.4 & 13.6 &  4.81 &  3.0 &  3.84 & 0.527 &  4 & $+39\,\uparrow$ \\
    teamchong         & 45.1 & 25.5 &  2.62 &  2.0 &  2.04 & 0.357 &  2 & $-31\,\downarrow$ \\
    ruvnet            & 64.7 & 26.8 &  3.09 &  3.0 &  1.98 & 0.398 &  1 & $+3\,\rightarrow$ \\
    obra              & 54.7 & 34.7 &  4.67 &  5.0 &  2.42 & 0.531 &  2 & $+26\,\uparrow$ \\
    mavam             & 56.3 & 15.4 &  6.35 &  6.0 &  3.38 & 0.500 &  4 & $+6\,\rightarrow$ \\
    philipp-spiess    & 67.8 & 37.5 &  2.48 &  2.0 &  1.55 & 0.375 &  0 & $+0\,\rightarrow$ \\
    \midrule
    Cohort            & 49.9 & 30.1 &  7.78 &  4.0 &  5.01 & 0.465 &  4 & $4\uparrow\!/\!4\rightarrow\!/\!1\downarrow$ \\
    \bottomrule
  \end{tabular}
  \end{lrbox}
  \settowidth{\rqoneshapewd}{\usebox{\rqoneshapebox}}
  \usebox{\rqoneshapebox}

  \smallskip
  \begin{minipage}{\rqoneshapewd}
  \scriptsize
  Cohort row: rhythm cells are the median of the nine developers, dispersion
  cells are computed across all developer-weeks and developer-days, and the slope
  cell counts classes. Reported numbers are per active day; the week-based
  numbers for comparison with the baseline are reported separately.
  Arrows mark slopes as $\uparrow$ growing,
  $\downarrow$ shrinking, or $\rightarrow$ with no detectable trend.
  \end{minipage}
\end{table*}

\textbf{Hyperactivity is sustained over months.} Eight of the nine developers
keep or raise their weekly commit volume over their active span of 25 to 34
weeks. Four grow, by $+39\%$ (\texttt{clubanderson}), $+35\%$
(\texttt{Dicklesworthstone}), $+26\%$ (\texttt{obra}), and $+23\%$
(\texttt{steipete}) per month; four keep their pace, with fitted changes of at
most $6\%$ and no detectable trend (\texttt{ruvnet}, \texttt{mavam},
\texttt{steveyegge}, \texttt{philipp-spiess}); only \texttt{teamchong}
shrinks ($-31\%$). We obtain these trends by fitting a Theil--Sen line to each
developer's weekly commit counts. Because weekly volumes differ by nearly two
orders of magnitude across the cohort, we report each slope in percent of that
developer's own fitted weekly level at the midpoint of their span. Weekly counts are strongly autocorrelated,
so 95\% confidence intervals come from a moving-block bootstrap on residuals
rather than the exact Sen interval; a trend is detected when its interval
excludes zero.

\textbf{The cohort works outside office hours.} The median developer of our cohort
places 49.9\% of commits inside their own densest eight-hour window, and the weekday
profile is near-uniform rather than peaked
(\autoref{fig:rq1-weekday-profile}): no single weekday carries more than 15.5\% of
the cohort's commits, against the 20\% an even spread over five working days would
give. The median developer makes 38\% of commits between 10:00 and 17:59, 28\%
at night (22:00--06:59), and 30.1\% across the weekend, against 55.6\% in office
hours and 17.2\% at night for pre-agent developers~\cite{Karyotakis2026}.

\textbf{Agents continue work while the developer sleeps.} Smoothed
hourly curves (Figure~\ref{fig:intra-day}) show two phases per developer: a
slowdown in which activity declines, followed by a speed-up. We measure the
slowdown as the longest run of consecutive hours whose commit rate stays below
the mean hourly rate. The cohort median is 9~h, with a range
of 8 to 13~h, and for all nine developers the quietest nine-hour window begins
between 22:00 and 06:00 local time. Commits do not stop during this phase; they only slow down:
over the full window the median developer averages 51 commits per active day and
the least active of the nine still averages 10, so the slowdown lowers the rate
without interrupting output. This is consistent with agents continuing work
while the developer rests, but timestamps alone cannot tell an agent's commit from
a developer working late.

\subsubsection{Bursts and collapses}
\textbf{Episodes of elevated activity.} We segment each developer's daily commit series into \emph{episodes},
maximal spans during which a smoothed log commit rate stays above that
developer's median rate. We smooth with centered moving averages of 7, 14, and 28
days, discard spans shorter than 7 days, and count the resulting spans. This reveals bursts and peaks at these resolutions.
Table~\ref{tab:rq1-episodes} reports the outcome.

\begin{table}[tbp]
  \caption{Episodes of elevated activity by developer. Cells list the weekly,
    bi-weekly, and monthly resolution in that order. A dash means the
    smoothing merges all activity into a single episode, so no inter-episode gap
    exists.}
  \label{tab:rq1-episodes}
  \centering
  \scriptsize
  \setlength{\tabcolsep}{4pt}
  \newcommand{\trip}[3]{\makebox[1.9em][r]{#1}/\makebox[2.1em][r]{#2}/\makebox[2.6em][r]{#3}}
  \begin{tabular}{lrrrr}
    \toprule
    & Episodes & Median length & Median gap & Commits inside \\
    Developer & (7/14/28\,d) & (7/14/28\,d) & (7/14/28\,d) & episodes (7/14/28\,\%) \\
    \midrule
    Dicklesworthstone & \trip{2}{2}{1}       & \trip{55}{56}{112}  & \trip{7}{5}{--}    & \trip{91.3}{91.3}{90.6} \\
    steipete          & \trip{7}{4}{2}       & \trip{14}{30}{59}   & \trip{8}{16}{49}   & \trip{84.3}{82.4}{76.6} \\
    steveyegge        & \trip{4}{2}{2}       & \trip{20}{44}{45}   & \trip{18}{8}{9}    & \trip{90.7}{85.3}{84.3} \\
    clubanderson      & \trip{2}{1}{1}       & \trip{54}{109}{109} & \trip{1}{--}{--}   & \trip{92.9}{94.2}{94.2} \\
    teamchong         & \trip{4}{3}{1}       & \trip{14}{25}{86}   & \trip{2}{15}{--}   & \trip{82.9}{79.2}{74.8} \\
    ruvnet            & \trip{8}{5}{2}       & \trip{11}{18}{56}   & \trip{15}{14}{9}   & \trip{82.4}{80.4}{78.4} \\
    obra              & \trip{5}{4}{3}       & \trip{13}{14}{9}    & \trip{20}{20}{42}  & \trip{76.4}{76.6}{73.6} \\
    mavam             & \trip{3}{2}{2}       & \trip{26}{59}{60}   & \trip{32}{59}{55}  & \trip{73.7}{73.4}{73.8} \\
    philipp-spiess    & \trip{3}{3}{2}       & \trip{13}{18}{51}   & \trip{40}{38}{75}  & \trip{96.8}{96.8}{93.3} \\
    \bottomrule
  \end{tabular}
\end{table}

\textbf{Developers differ in how often their pace changes.} At weekly resolution
the episode count ranges from 2 (\texttt{Dicklesworthstone}, \texttt{clubanderson})
to 8 (\texttt{ruvnet}), separating developers who work continuously at a high rate
from those who alternate between intense stretches and lulls.
\texttt{clubanderson} is the clearest case of the first: their episodes merge
into a single 109-day span at bi-weekly resolution, so they sustain output for
months with only brief dips. \texttt{ruvnet} is the clearest case of the second, with 8
episodes of about 11 days separated by gaps of about 15 days, and still shows multiple episodes at monthly resolution.

\textbf{Half of the days carry most of the output.} By construction, days above
the median rate hold more than half of the commits; the finding is the size of
that excess. Splitting at the median puts
42\% to 50\% of days inside an episode for every developer, but those days hold
73.4\% (\texttt{mavam}) to 96.8\% (\texttt{philipp-spiess}) of commits at
bi-weekly resolution. That share moves by only 3.9 percentage points on average
across the three resolutions, whereas the range between developers stays closer
to 20 percentage points: 73.7\% to 96.8\% at weekly, and 73.6\% to 94.2\% at
monthly. Each developer thus has a stable way of distributing their work:
\texttt{philipp-spiess} packs almost all of it into intense stretches, while
\texttt{mavam} keeps 26.6\% of it in the quieter days between them.

\textbf{The largest collapses cluster around the turn of the year.} Seven of
the nine largest collapses begin between 8 December 2025 and 12 January 2026.
The largest are \texttt{Dicklesworthstone}'s fall from 6,532 to 2,576 weekly
commits over two weeks in February 2026 and \texttt{steipete}'s slide from 1,962
to 162 over four weeks starting early January 2026. A collapse is a maximal run of consecutive weeks with strictly decreasing
commits, ranked by its drop from peak to valley; we keep the three largest per
developer (\autoref{fig:agent-use-over-time}). Of the 74 runs we detect, between
five and ten per developer, the smaller ones are week-to-week noise rather than
a sustained decline.

\subsubsection{Dispersion across repositories}

\textbf{Dispersion measures.} We count, per week, the repositories in which a developer made at least two
commits, following the definition of actively maintained projects used by
Da~Mota~et~al.~\cite{Damota2022deep}, and summarize the distribution of a week's
commits over its repositories with the Gini coefficient, where 1 means all
commits go to one repository. Weeks are ISO calendar weeks, assigned from each
commit's UTC day. A repository switch is a
pair of consecutive commits that target different repositories; we count switches
per day and per session, and repos/day counts the distinct repositories touched
on one UTC day. We report repos/day as the mean over active days, which weights
every day equally, and also on the per-developer-week basis that the pre-agent
baseline uses, where each week contributes its own mean over its active days.
Table~\ref{tab:rq1-shape} reports the result.

\textbf{Breadth varies by more than an order of magnitude.} Across all 268
developer-weeks the cohort averages 7.78 active repositories per week and the distribution
is skewed: per developer the median ranges from 2 (\texttt{philipp-spiess}) to
34 (\texttt{Dicklesworthstone}).

\textbf{The cohort reaches more active repositories per week than pre-agent prolific
developers.} On the 212 weeks in which a developer worked in at least two
repositories the mean is 9.60 and the median is 5, the busiest week holding 93
repositories with at least two commits. Vasilescu et al.~\cite{Vasilescu2016sky}
report 3.70 repositories per week (median 3, maximum 18) for the prolific
developers in their multi-project weeks, which makes our mean roughly 2.5 times
their baseline and our maximum 5 times theirs.

\textbf{Attention is unevenly divided.} The median weekly Gini coefficient is
0.465, so commits do not divide evenly over the repositories a developer works in
during a week. Wide reach coincides with uneven attention: the two developers with the widest reach have the highest Gini,
\texttt{steipete} at 0.781 and \texttt{Dicklesworthstone} at 0.701, while the two
lowest values belong to \texttt{steveyegge} (0.098) and \texttt{teamchong}
(0.357), both working in a median of just two repositories. Working across many
projects therefore does not mean spreading effort evenly across them.

\textbf{The cohort works in more repositories per day than pre-agent developers.}
99\% of repository switches fall inside one UTC day, and the cohort touches a mean of 5.01 distinct repositories
per active day (median 2), or 5.16 and 2.5 when averaged per developer-week over the 212 multi-repository weeks as
Vasilescu et al.~\cite{Vasilescu2016sky} do, against their 1.44 and 1.33 projects.
The mean is influenced by \texttt{Dicklesworthstone} (18.28 per day); the
median developer touches 2.42 repositories per active day. Our
busiest week reaches 41.4. Per developer, median repositories per day range from
1 (\texttt{philipp-spiess}) to 18.5 (\texttt{Dicklesworthstone}).

\textbf{Developers switch repositories inside a session, not between sessions.}
Median switches per day range from 0 to 168.5 across developers, with \texttt{Dicklesworthstone} peaking at
1,292 switches in a day and \texttt{steipete} at 355. The top 5\% of sessions by
switch count hold 79\% of all switches, the longest 5\% hold 64\%, and only 4.2\%
of switches span two sessions. The share that does span sessions is 1.3\% for
\texttt{Dicklesworthstone}, whose median session lasts 40 minutes, and 60.3\% for
\texttt{philipp-spiess}, whose median session lasts 2 minutes.

\textbf{One developer commits for up to 62.5 hours without a 30-minute pause.}
The 30-minute threshold assumes that a developer stops committing, and
\texttt{Dicklesworthstone} rarely does: their median interval between
consecutive commits is 24 seconds, and in April 2026 they have four sessions
longer than 40 hours, spanning 62.5, 57.5, 44.0 and 42.3~h and containing 2,456,
2,619, 2,335 and 2,149 commits across 24, 34, 42 and 24 repositories. This goes beyond
human working sessions, and breaks the session segmentation from prior work.
This is one of the clearest examples of agent activity clearly exceeding human abilities,
implying that commit timestamps cannot be read as a developer's working time.

\begin{rqanswer}{RQ1}
Hyperactive developers keep committing at night and on weekends as opposed to pre-agent 9-5 schedules.
The median developer touches 2.42 repositories per active day, against 1.44 projects for pre-agent prolific developers.
One developer runs sessions of up to 62.5 hours, with a median of 24 seconds between commits.
For research, the commit timestamps of such developers cannot be trusted to study human working time: effort models built on them must be revised.
\end{rqanswer}

\subsection{RQ2: Coding Agent Harness Usage}
\label{sec:rq2-results}

\subsubsection{Harness rate over developers}

\textbf{Dicklesworthstone and ruvnet have high detected harness rates.}
\autoref{fig:agent-use-over-time} shows the weekly commit volumes of all nine
developers, split by detected harness.
Dicklesworthstone has a mean of 72.7\% and a median of 79.6\% per week (STD =
22.9). Ruvnet has a mean of 75.0\% and a median of 77.4\% per week (STD = 20.4).
In both cases, nearly all detected signals identify Claude Code.

\textbf{Harness signals measure disclosure, not use.}
Philipp-spiess, steipete, and teamchong have low detected harness rates:
philipp-spiess has a mean of 5.1\% and a median of 2.0\%
(STD = 7.6), steipete has a mean of 2.8\% and a median of 2.1\% (STD = 3.2), and
teamchong has a mean of 0.4\%, a median of 0\%, and a maximum of 4.5\% per
week (STD = 1.0). As described in \autoref{sec:confirmation}, we contacted all the developers:
the 7 that replied (including steipete and teamchong) confirmed their extensive agent usage.
Thus, these low detection rates likely reflect disabled attribution metadata and
harnesses that leave no detectable commit-level trace, rather than an absence of
agent use.
Across the cohort, 60.1\% of the commits of the median developer carry no harness signal,
and no signal is the largest category for six developers (clubanderson, mavam,
obra, philipp-spiess, steipete, and teamchong); for steveyegge, Claude Code and no
signal are nearly tied, at 45.4\% and 46.1\% of commits.

\textbf{The other developers have intermediate detected harness rates.}
Mavam, steveyegge, obra, and clubanderson have median weekly agent harness rates
between 15\% and 54\%. For clubanderson, the weekly analysis begins in December
2025 because the preceding months contain no substantial activity, as the developer confirmed when we reached out.

\subsubsection{Harness rate over commits}
\textbf{More than half of commits have no detectable harness signal.} Of the
analyzed commits, 75,610 (51.58\%) contain no detectable agent harness signal.
Of the
remaining 70,977 commits, 67,358 (94.90\%) are attributed to Claude Code,
followed by 1,762 with multi-agent signals (2.48\%), 1,086 for Codex (1.53\%),
352 for GitHub Copilot (0.50\%), 209 for Amp (0.29\%), and 97 for Gas Town (0.14\%).
The remaining harnesses each have less than 0.1\% of the commit share.

\textbf{Harness-signal frequencies reflect both usage and detectability.}
Detected harness activity tracks total commit volume closely (Pearson's r = 0.89 over 35 weeks), so busy weeks contain more agent-signaled commits as well. The agent share of commits is only weakly related to volume (r = 0.40), indicating that weeks with more work are usually not weeks with proportionally more visible agent use.
This separation indicates that increases in detected agent activity track overall output rather than a shift in how developers work, 
which could mean that the developers have mostly settled on a harness and workflow they like, with experimentation being rare.

\begin{figure*}[tbp]
  \centering
  \includegraphics[width=\textwidth]{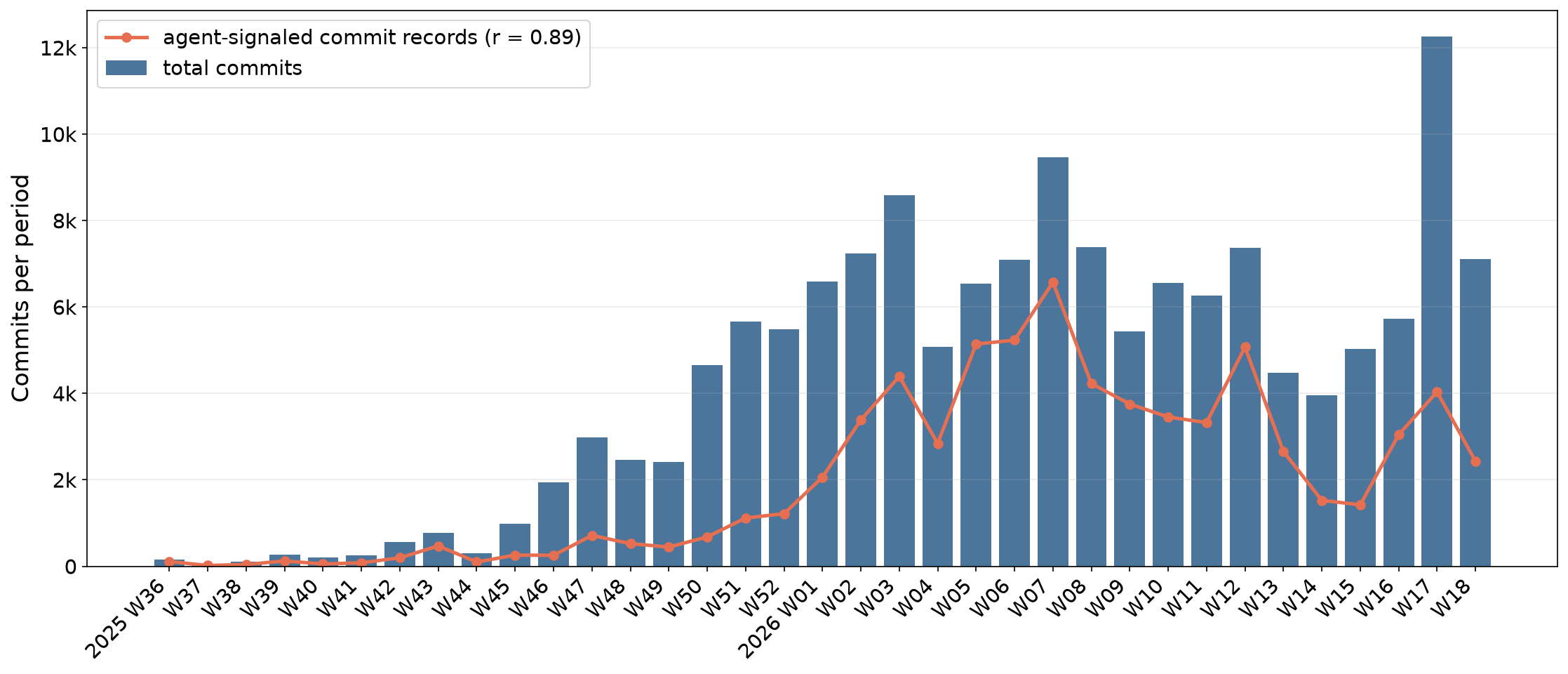}
  \caption{The co-evolution of overall commit volume (bars) with commits carrying agent harness signals (line).}
  \label{fig:harness-frequency-commit-volume-coevolution}
\end{figure*}

\begin{figure}[tbp]
  \centering
  \includegraphics[width=.85\linewidth]{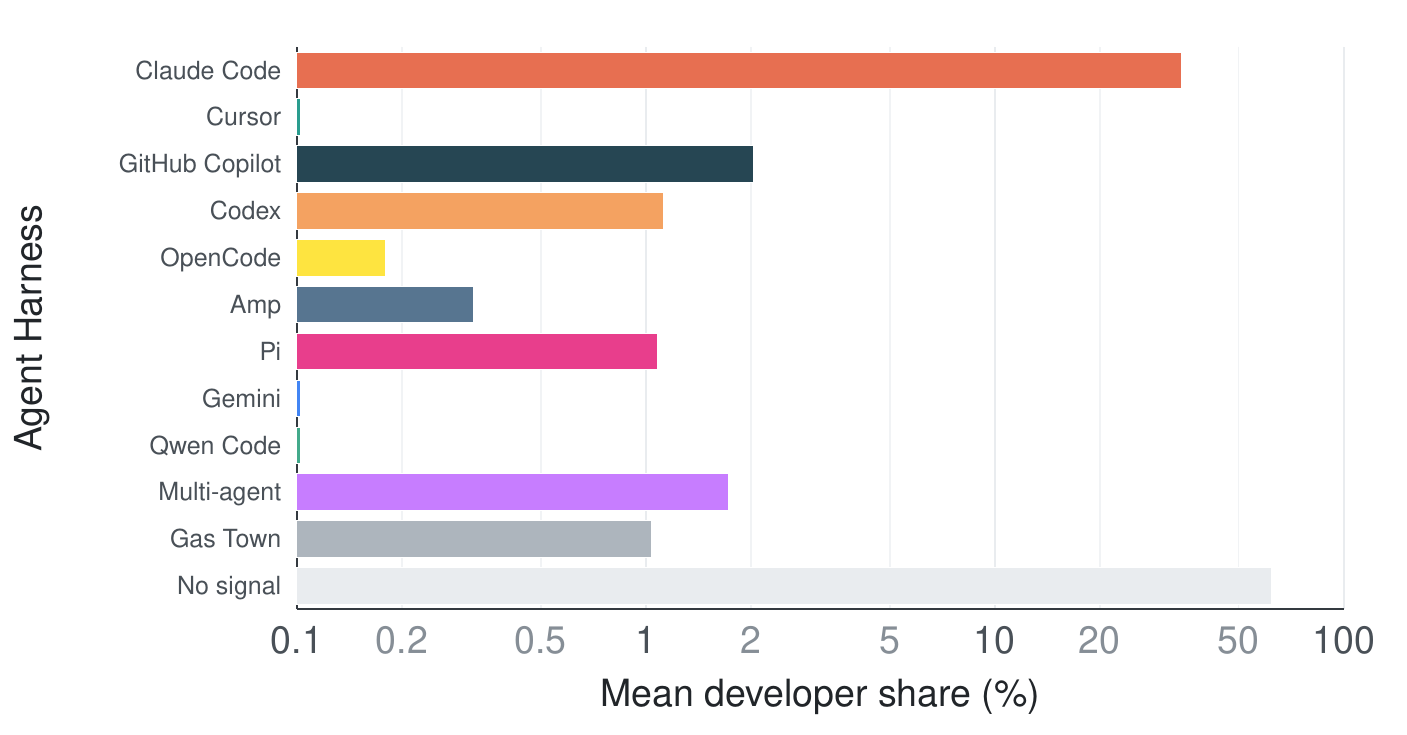}
  \caption{Harness frequency weighted by developer. For each harness, the bar shows the mean share of commits attributed to it across developers, normalizing for the differing commit volumes of individual developers. The horizontal axis is logarithmic.}
  \label{fig:harness-frequency-weighted}
\end{figure}

\textbf{Claude Code dominates partly because it discloses itself by default.}
Claude Code's dominance reflects both its adoption and a visibility advantage
from its default attribution settings.\footnote{\claudecodeattributionurl} The unnormalized distribution is also heavily
skewed by a few highly prolific developers, which is why
\autoref{fig:harness-frequency-weighted} reports the per-developer mean share
instead.

\subsubsection{Harness diversity}

\textbf{Most developers have a single dominant detectable harness.} Claude Code
is the most frequent signal for seven of the nine developers, and the dominant one
for Dicklesworthstone, obra, clubanderson, mavam, and ruvnet;
Codex is dominant for steipete and philipp-spiess.

\textbf{Steveyegge has the most diverse detected harness signals.} Multi-agent
signals from Claude Code and Gas Town account for about 20--40\% of commits in
several weeks. These results describe detectable traces, not actual harness
diversity, which is abstracted away when code is committed.

\subsubsection{Harness switch events}
\begin{figure*}[tbp]

  \centering
  \captionsetup[subfigure]{skip=1pt}
  \begin{subfigure}{0.31\textwidth}
    \includegraphics[width=\linewidth]{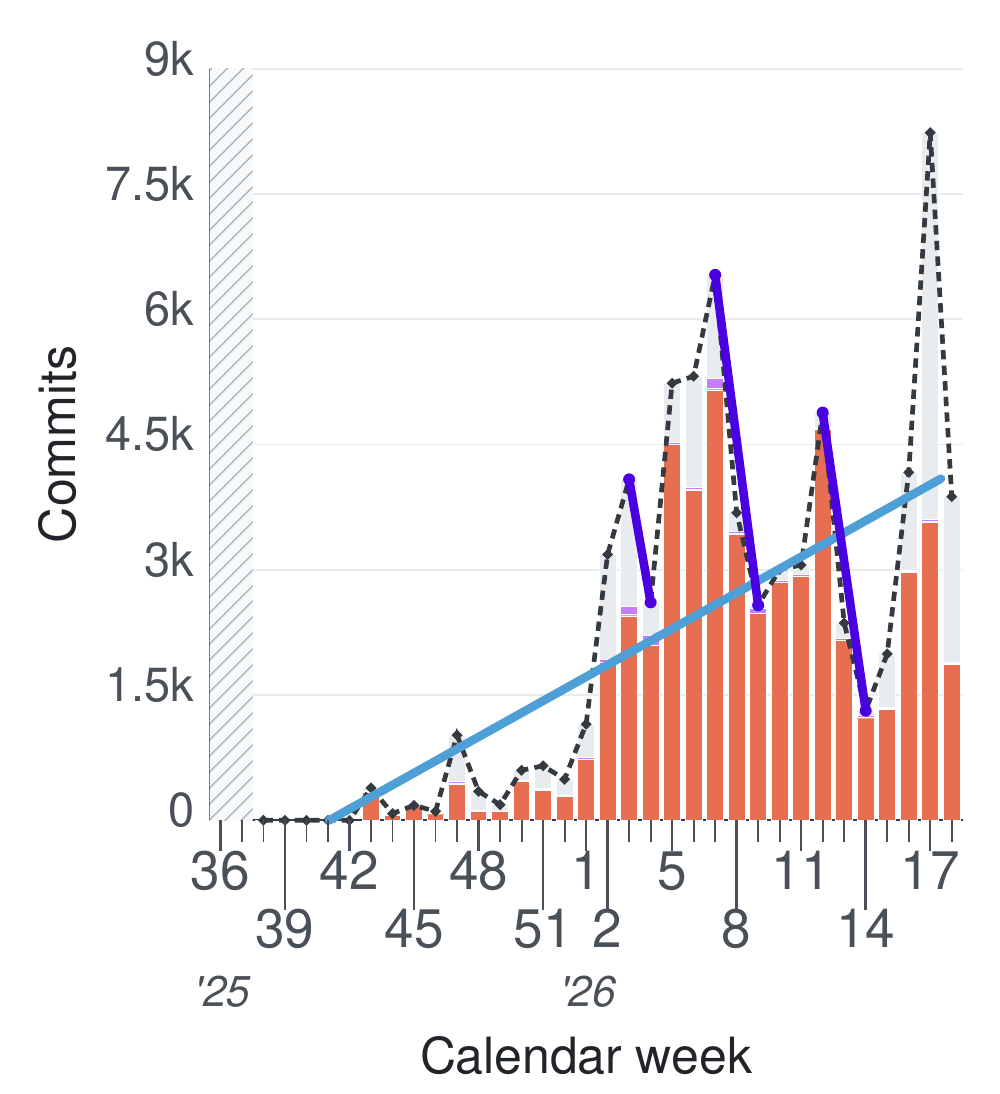}
    \caption{Dicklesworthstone}
  \end{subfigure}\hfill
  \begin{subfigure}{0.31\textwidth}
    \includegraphics[width=\linewidth]{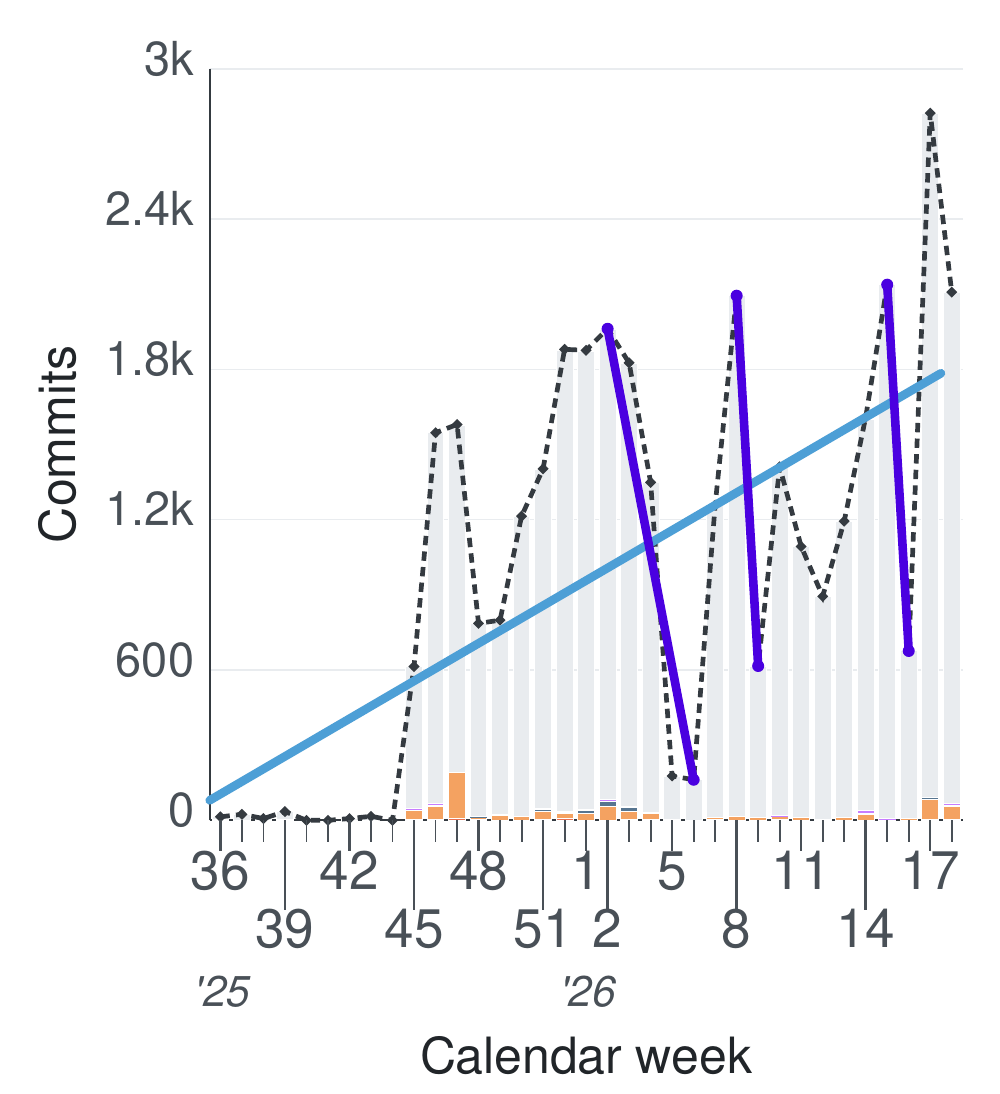}
    \caption{steipete}
  \end{subfigure}\hfill
  \begin{subfigure}{0.31\textwidth}
    \includegraphics[width=\linewidth]{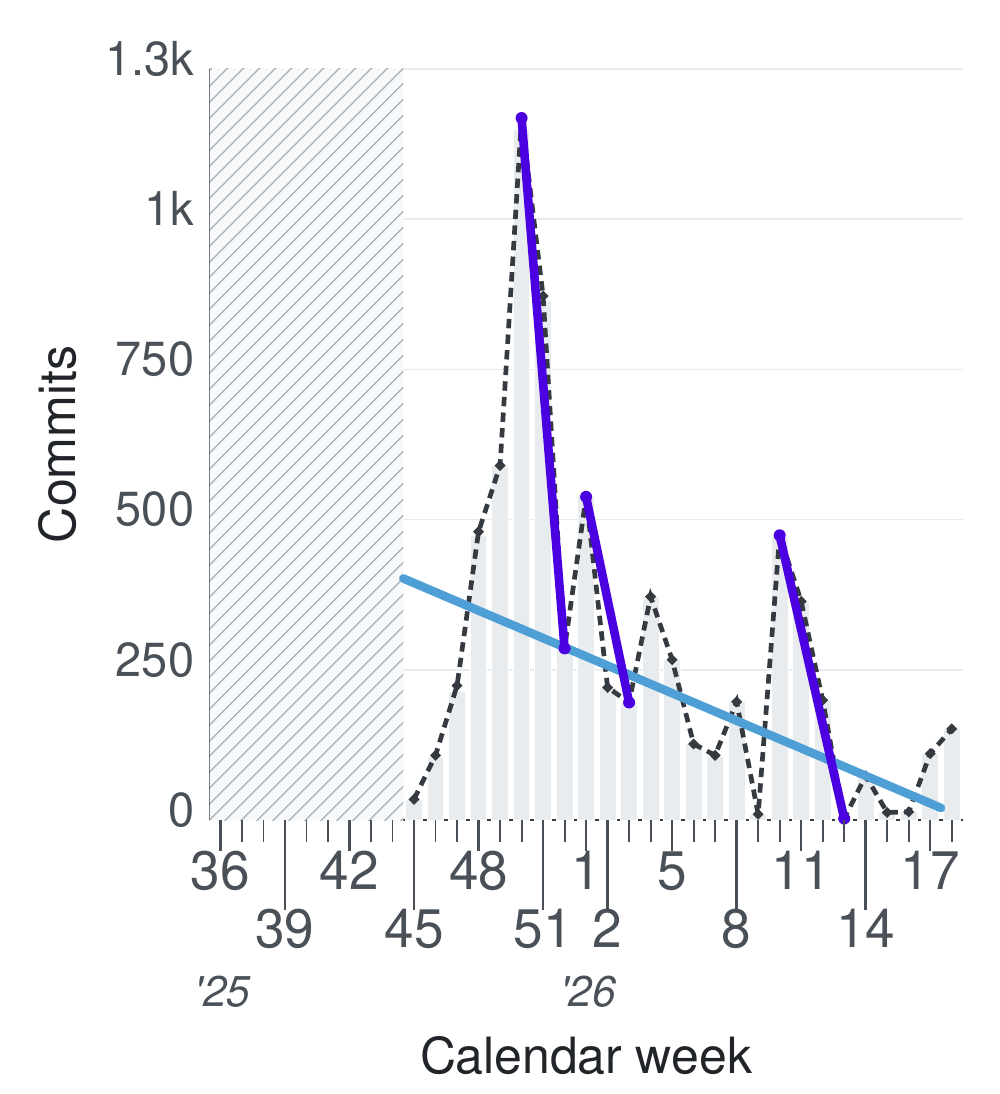}
    \caption{teamchong}
  \end{subfigure}
  \par\vspace{1.5ex}

  \begin{subfigure}{0.31\textwidth}
    \includegraphics[width=\linewidth]{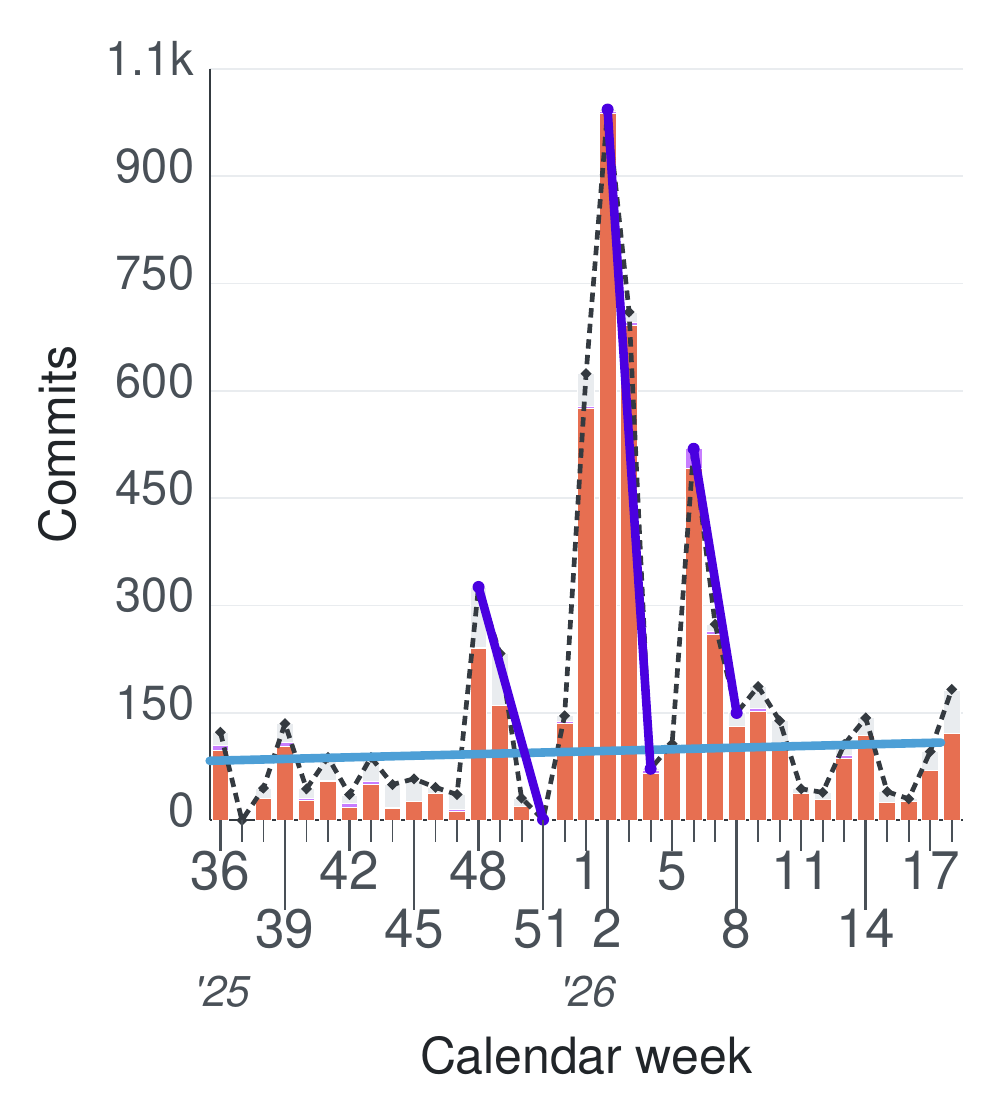}
    \caption{ruvnet}
  \end{subfigure}\hfill
  \begin{subfigure}{0.31\textwidth}
    \includegraphics[width=\linewidth]{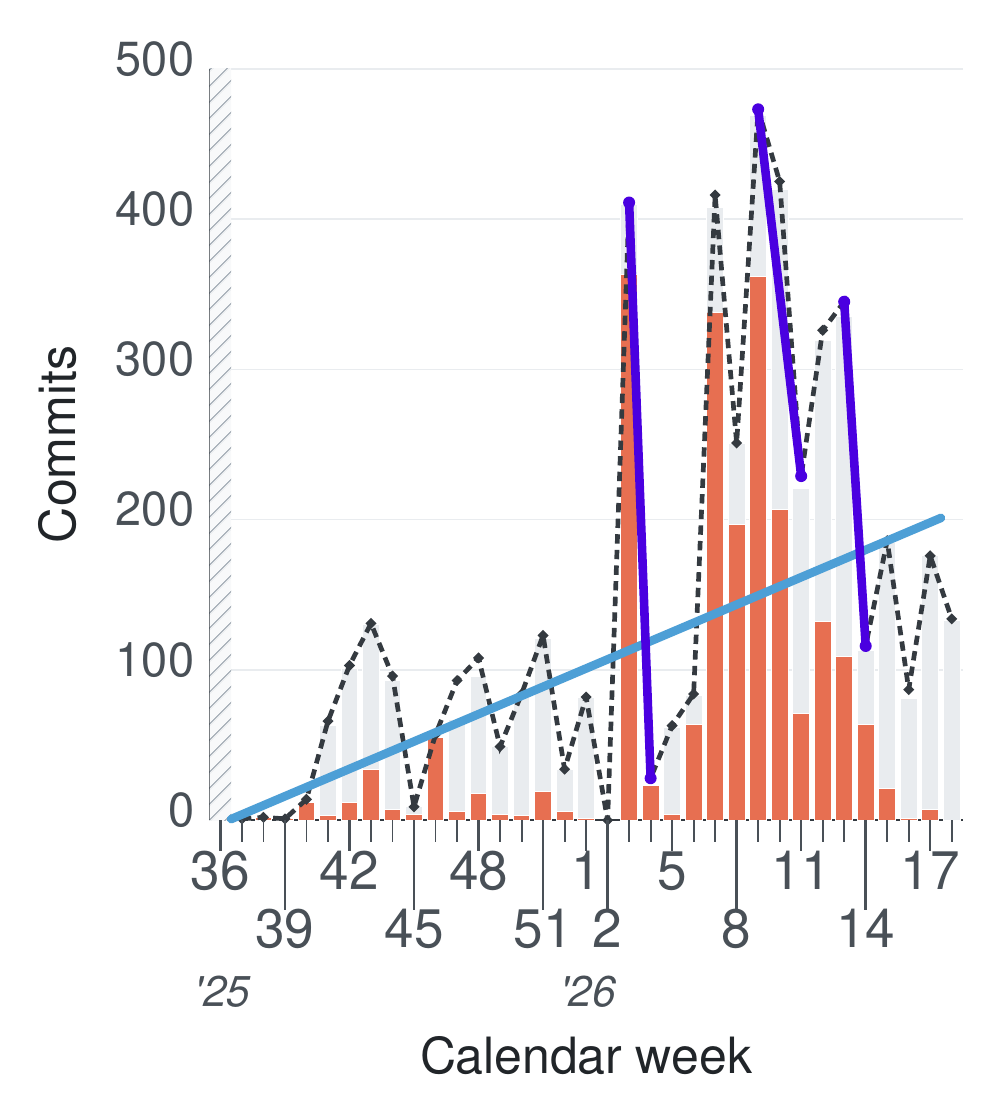}
    \caption{obra}
  \end{subfigure}\hfill
  \begin{subfigure}{0.31\textwidth}
    \includegraphics[width=\linewidth]{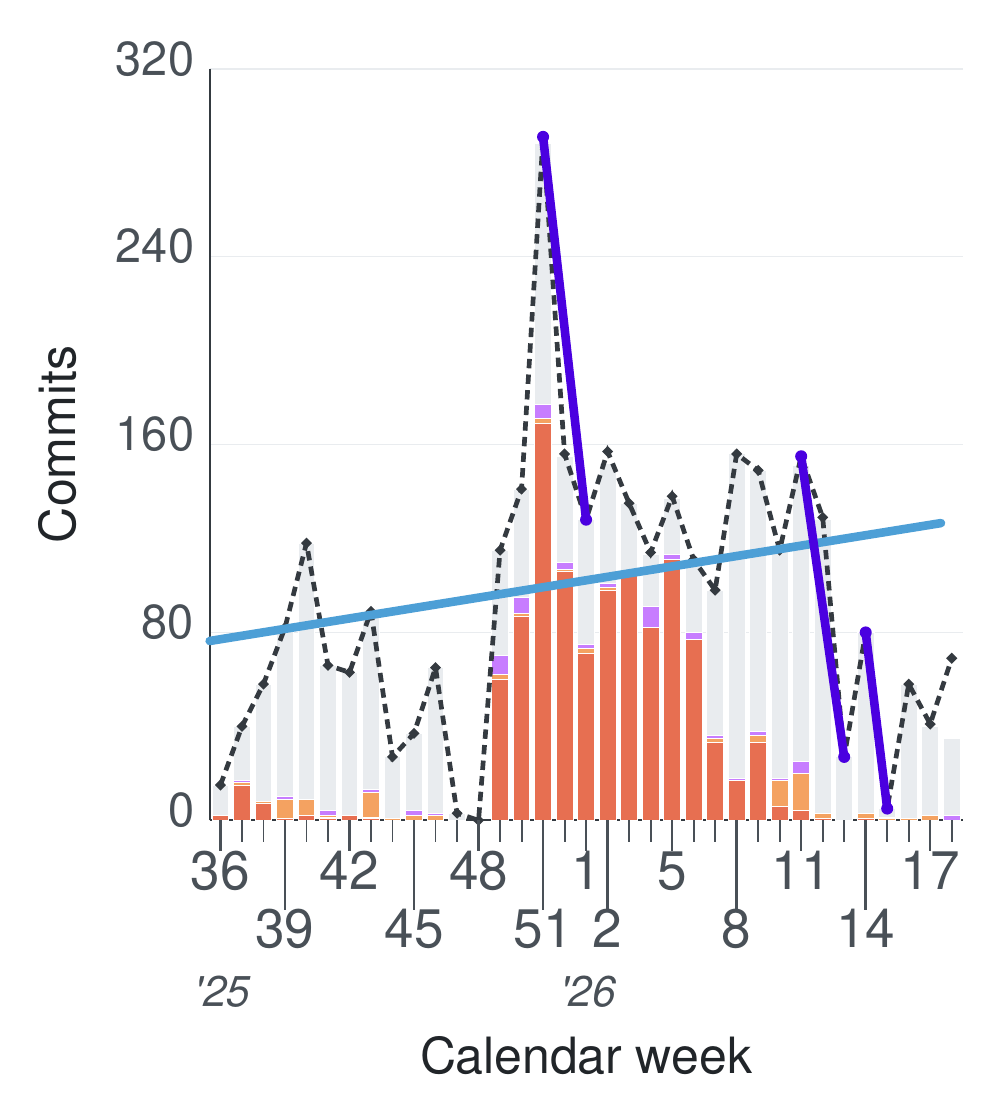}
    \caption{mavam}
  \end{subfigure}
  \par\vspace{1.5ex}

  \begin{subfigure}{0.31\textwidth}
    \includegraphics[width=\linewidth]{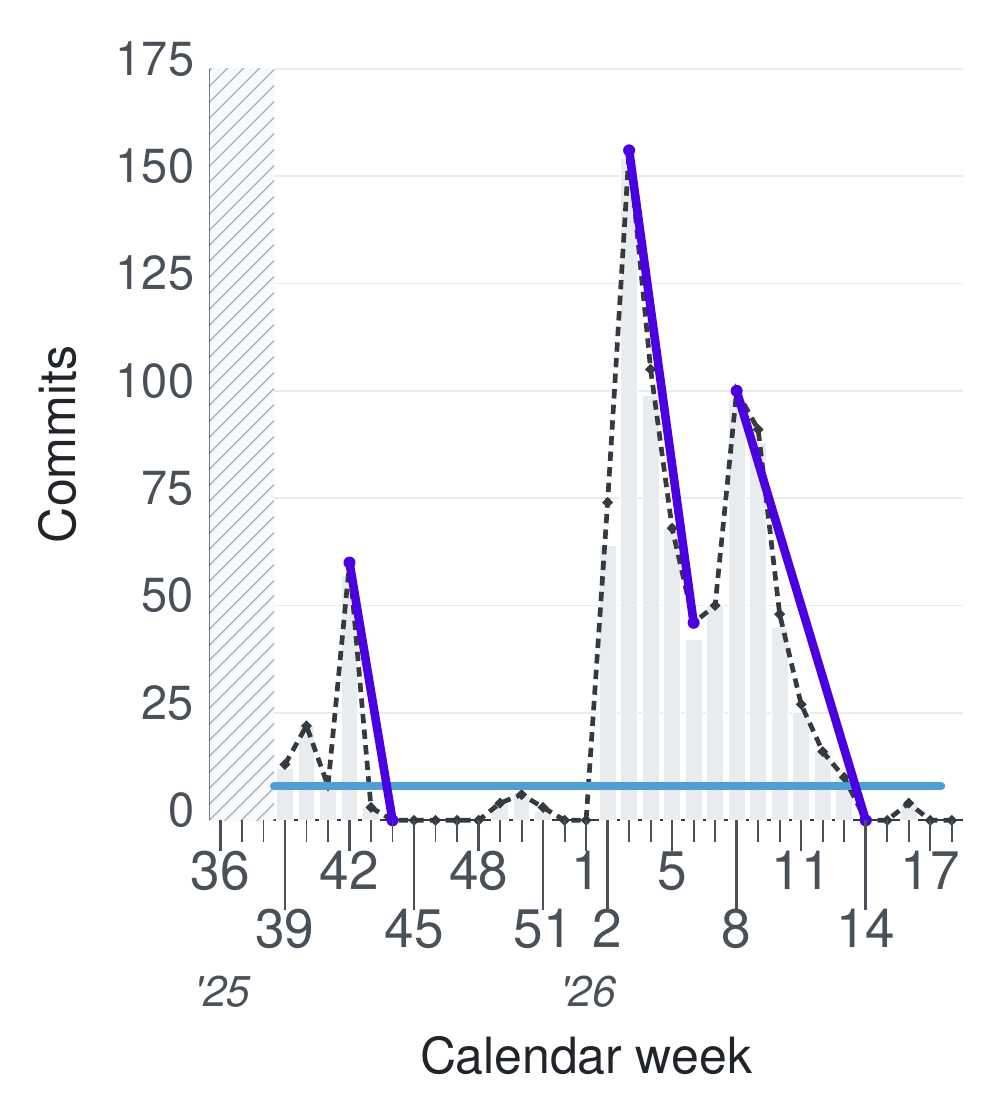}
    \caption{philipp-spiess}
  \end{subfigure}\hfill
  \begin{subfigure}{0.31\textwidth}
    \includegraphics[width=\linewidth]{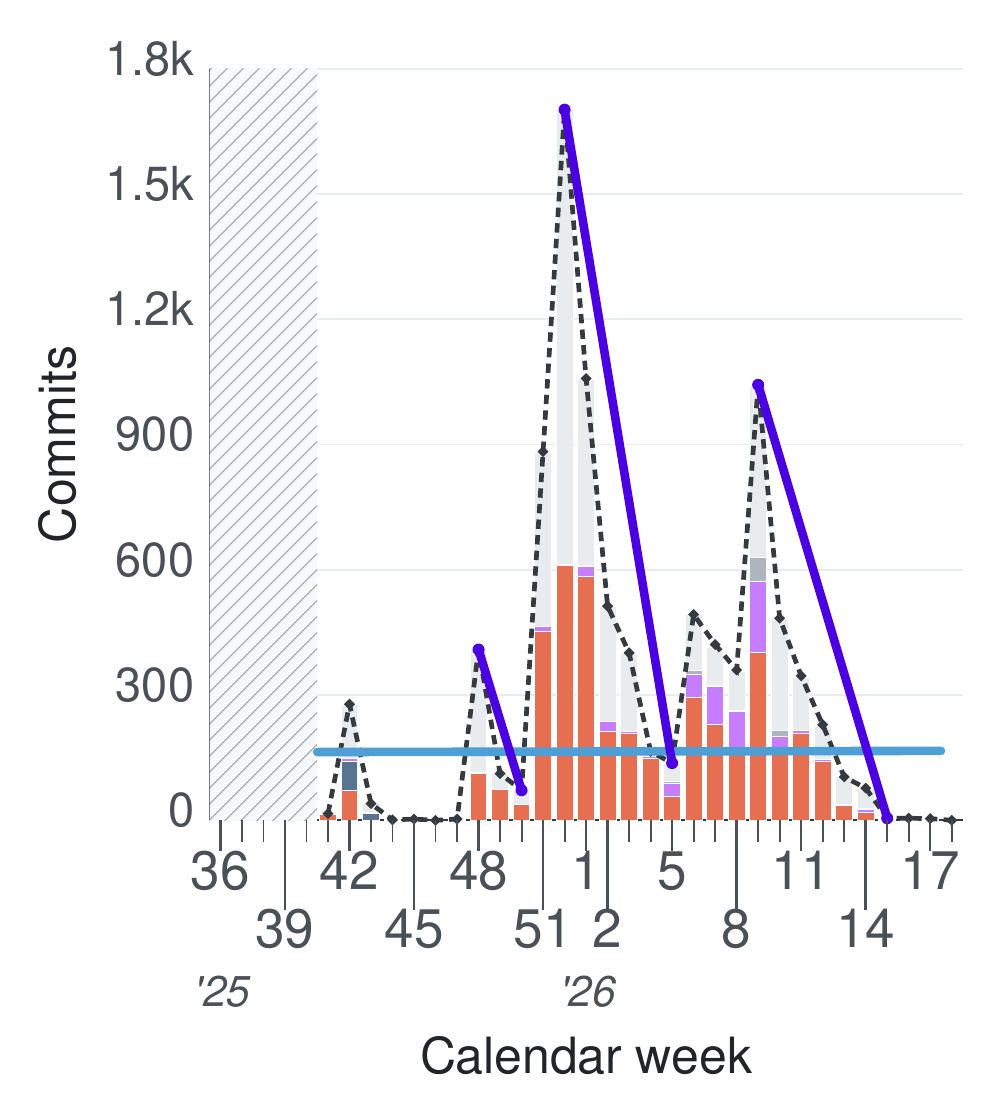}
    \caption{steveyegge}
  \end{subfigure}\hfill
  \begin{subfigure}{0.31\textwidth}
    \includegraphics[width=\linewidth]{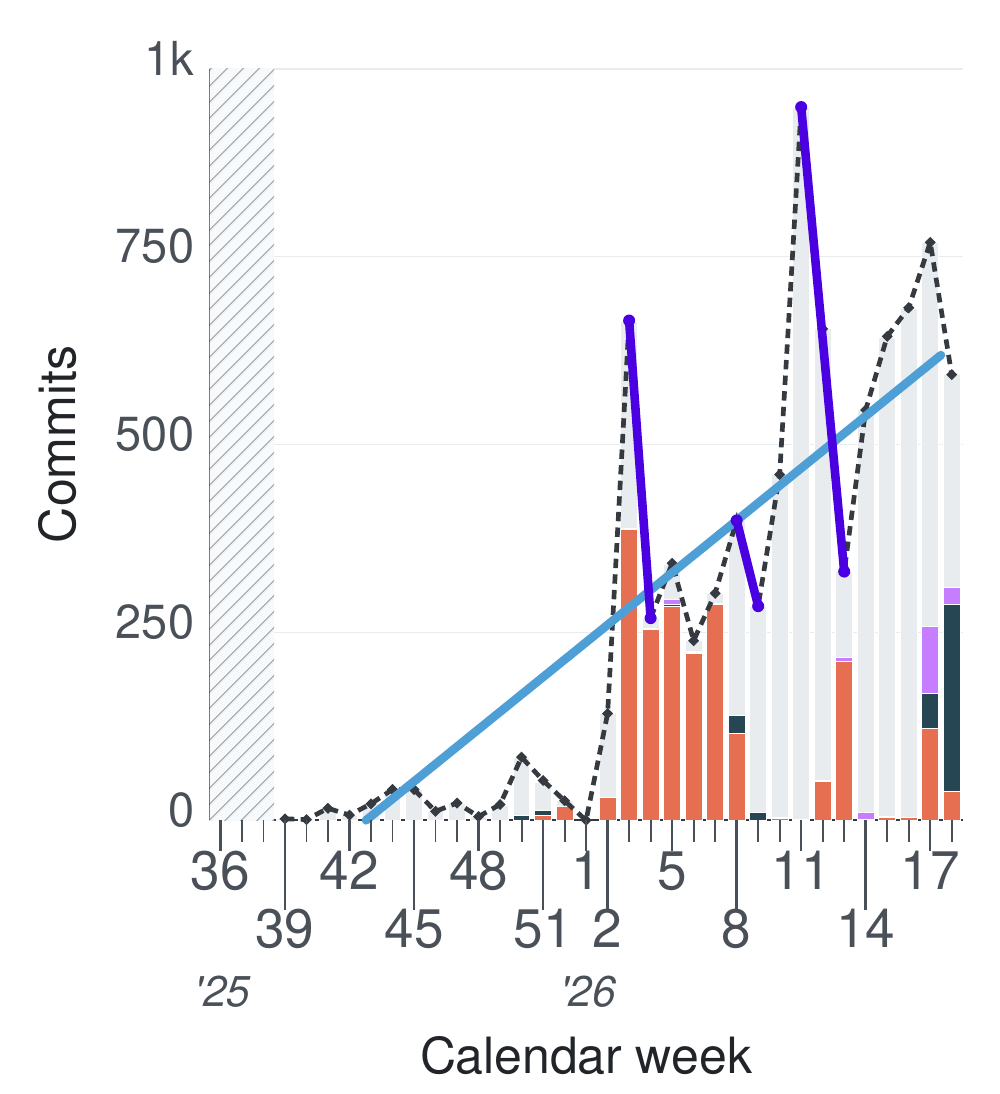}
    \caption{clubanderson}
  \end{subfigure}
  \par\vspace{0.5ex}
  \begin{center}
    \includegraphics[width=\textwidth]{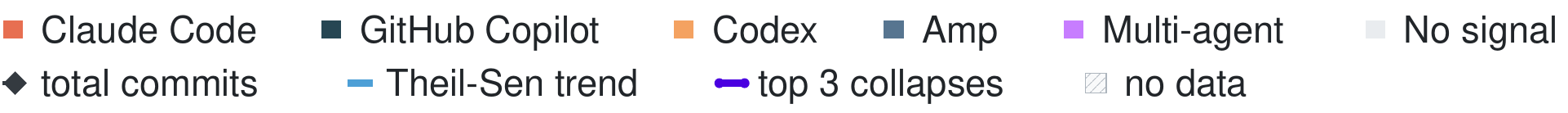}
  \end{center}
  \caption{Absolute weekly commit volumes attributed to each detected agent harness for every developer. Stacked bars show the distribution of detected agent harnesses per week. The line indicates total weekly commits; harnesses with fewer than 50 commits over the observation period are omitted from the stacked bars. All panels share the same observation window, from 2025-09-01 (CW36 2025) to 2026-04-30 (CW18 2026); hatched regions mark weeks before a developer's first observed commit. The blue line is the Theil--Sen trend over each developer's active span, and violet segments mark their three largest collapses from peak to valley; both exclude the partial final week.}
  \label{fig:agent-use-over-time}
\end{figure*}

\textbf{Developers try another harness for a week, then return to their usual one.}
Dicklesworthstone, ruvnet, philipp-spiess, steipete, and teamchong keep the same
harness-signal profile over the whole window (\autoref{fig:agent-use-over-time}).
The other four (clubanderson, mavam, obra, steveyegge) fluctuate, both in the
ratio of attributed to non-attributed commits and in the harnesses the signals
point to. These deviations are often limited to a single week, and appear to be
phases where a developer tried out a different harness, and then went back to
their old harness afterwards.
For example, this can be observed for clubanderson (no harness signals between the weeks of 2026-02-16 and 2026-04-20, with an exception in the week of 2026-03-23) and mavam (a clear change starting in the week of 2025-12-01, and a more gradual change from 2026-02-09 until 2026-03-16).

\textbf{Harness switches are hard to detect from commits.} The main source for switch events is changes in the signal to no-harness-signal ratio, which might be more impacted by variations in the workflows leading to commits. More work is needed to identify additional signals and heuristics for identifying harness switch events.

\subsubsection{Task-Harness Coupling}

\begin{figure*}[tbp]
  \centering
  \includegraphics[width=\linewidth]{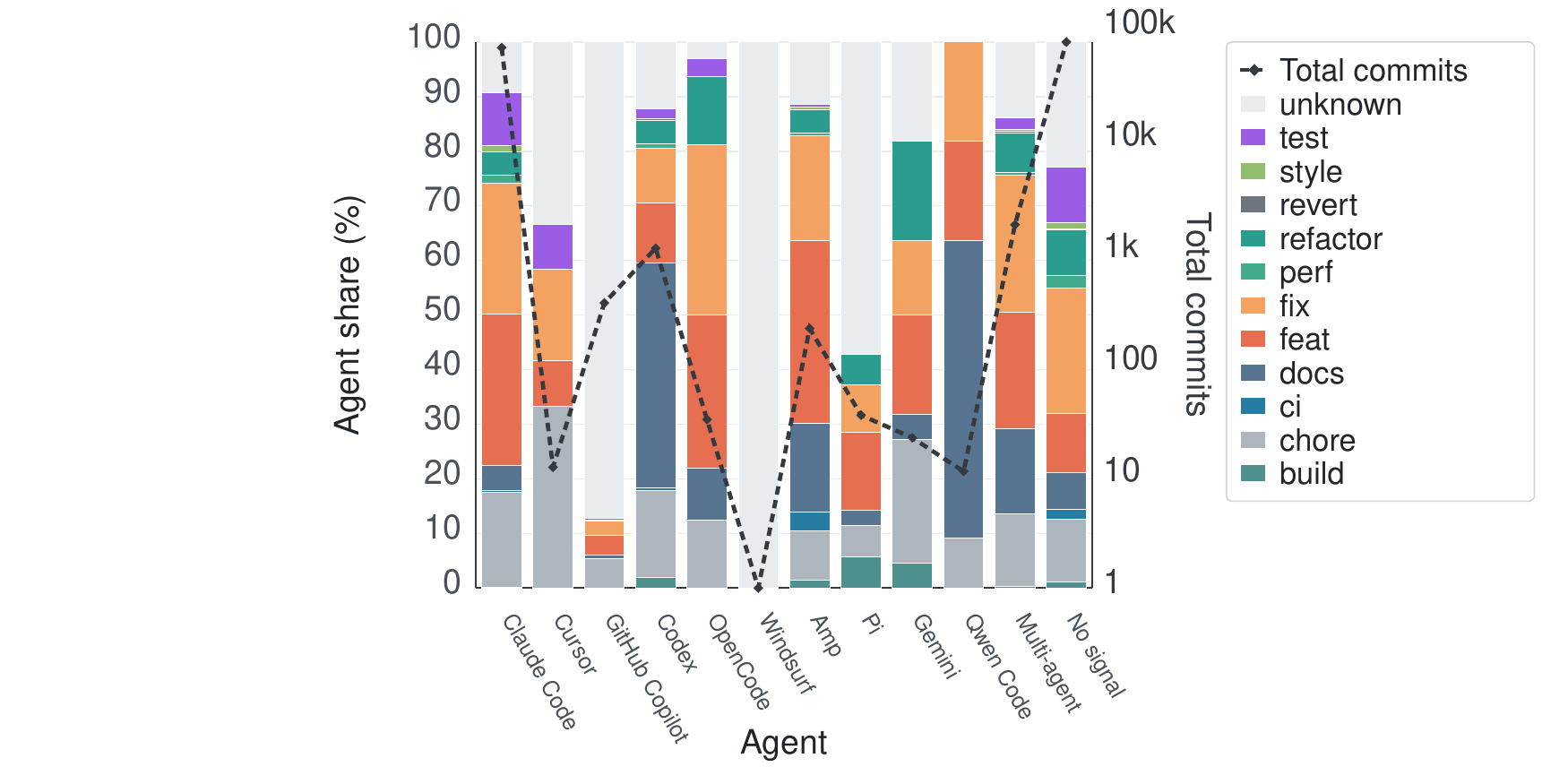}
  \caption{Distribution of commit types by agent harness, showing the percentage of each task type performed by different agents.}
  \label{fig:commit-types-by-agent-percentage-log}
\end{figure*}

\textbf{Claude Code signals concentrate on \texttt{feat} and \texttt{chore}
commits.} \texttt{chore} and \texttt{feat} are mostly associated with Claude
Code, whereas \texttt{build}, \texttt{ci}, \texttt{docs}, \texttt{perf},
\texttt{refactor}, and \texttt{revert} are predominantly unattributed
(\autoref{fig:commit-types-by-agent-percentage-log}). Two causes may contribute.
First, composition: unattributed commits come mostly from developers whose
harness does not disclose itself, steipete alone contributing about 34,000 of
the 75,610, so the unattributed column reflects their task mix; Codex,
steipete's most frequent detected harness, labels 41.3\% of its attributed commits as \texttt{docs}. Second,
developers may delegate feature work to an agent session that commits with its
default trailer, while they run maintenance tasks through other tools or by hand.

\textbf{Conventional Commit label coverage varies sharply by harness.} The share
of commits without a recognized Conventional Commit type is 87\% for GitHub
Copilot but only 9\% for Claude Code, and lower for several other harnesses
(\autoref{fig:commit-types-by-agent-percentage-log}).
Whether it comes from harness defaults or from developer instructions, the
format of a commit message thus carries harness information beyond its trailers.
Combined with trailers, message format is a candidate signal to attribute part of
the 75,610 commits that carry no harness signal.

\textbf{Six task labels cover 94\% of labeled commits.} Across the corpus,
83.4\% of commits carry a Conventional Commit label. The most common are
\texttt{fix} (27.9\% of labeled commits), \texttt{feat} (22.5\%),
\texttt{chore} (17.0\%), \texttt{test} (11.7\%), \texttt{refactor} (7.8\%), and
\texttt{docs} (7.3\%). For every harness and for unattributed commits, the three
most common labels fall within \texttt{feat}, \texttt{fix}, \texttt{docs},
\texttt{chore}, and \texttt{refactor}. \texttt{perf}, \texttt{style},
\texttt{ci}, and \texttt{revert} together cover 5.1\% of labeled commits, too few
to characterize most harnesses reliably.

\textbf{Several harnesses have narrow detected task profiles.} Qwen Code is limited
to \texttt{feat}, \texttt{fix}, \texttt{docs}, and \texttt{chore}; Cursor shows
a similarly narrow profile but includes \texttt{test}. Codex has
\texttt{docs} as its largest category while covering more task types, whereas
GitHub Copilot is concentrated in \texttt{feat}, \texttt{fix}, and \texttt{chore}.
Qwen Code exclusively uses Conventional Commit labels.

\begin{figure*}[tbp]
  \centering
  \includegraphics[width=\linewidth]{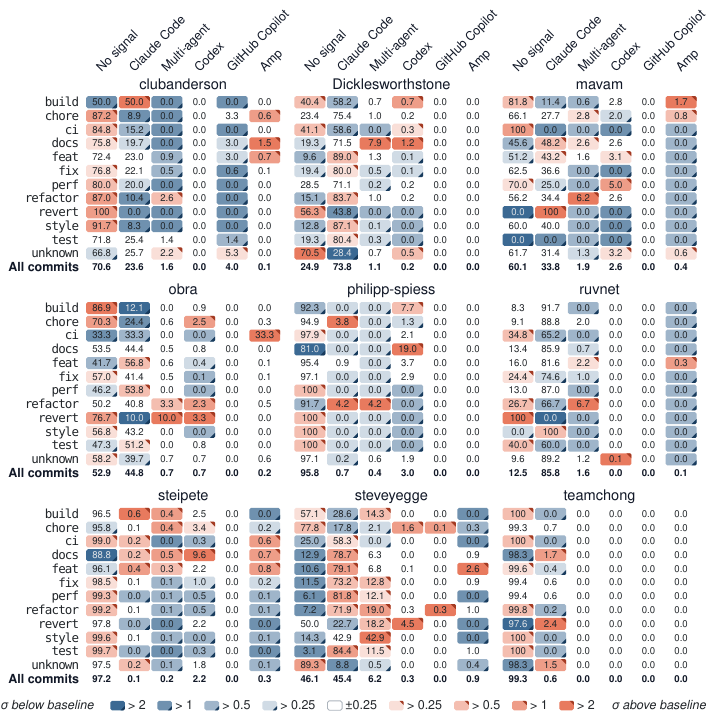}
  \caption{Task--harness coupling per developer: share of each commit type per
    harness, colored by its deviation from the developer's overall share of that
    harness (bottom row), in standard deviations across commit types. Six
    most-used harnesses shown.}
  \label{fig:colored-tables}
\end{figure*}

\begin{rqanswer}{RQ2}
For the studied hyperactive developers, 40\% of the commits carry a detectable harness signal.
Claude Code is the most frequent signal for seven of the nine developers.
Upon reaching out to these developers they reported that this is due to default attribution and may not be representative of their actual harness usage.
Researchers must be aware that commit trailers measure disclosure, not agent use, so studies that count agent commits by trailers only significantly undercount agent work.
\end{rqanswer}

\subsection{RQ3: Commit Characteristics}
\label{sec:rq4-results}

This section describes the shapes of commits produced by the AI-augmented developers. We report on churn and focus breadth of commits, taking into consideration the type or scope of each commit.

\subsubsection{Commit size and breadth}

\textbf{The typical commit is focused, with extreme outliers.}
\autoref{tab:rq4-churn-scattering} and \autoref{tab:rq4-breadth} report the per-commit distributions.
The median commit changes 27 (philipp-spiess) to 88 (Dicklesworthstone) lines,
touches one file for ruvnet and two for every other developer, and spans one
top-level directory.
Between 76.4\% (ruvnet) and 89.0\% (steveyegge) of commits stay within five files, and commits spanning more than one top-level directory are a minority, from 15.3\% (clubanderson) to 41.3\% (obra).
These medians describe compact changes, while the p95 and maximum values show
that every developer also produces much broader commits.
The typical commit is therefore well scoped: for every developer, at least 76\% of commits stay within five files, and broad commits are a tail rather than the norm. 

\textbf{Commits are three to five times larger than before agents.}
The median across all commits changes 70 lines (\autoref{tab:rq4-churn-scattering}), and the median developer's median commit 63 lines, three to four times the pre-agent median of 15 to 24 lines per commit (Section~\ref{sec:baseline}).
Our churn counts lines in all file types, of which less than a third is code (\autoref{fig:rq4-commit-categories}), so the ratio overstates the growth of code changes.
Every developer is above the pre-agent median range, from 27 lines (philipp-spiess) to 88 (Dicklesworthstone).

\begin{table}[tbp]
  \caption{Per-commit churn and changed files distributions by developer.}
    \label{tab:rq4-churn-scattering}
  \centering
  \scriptsize
  \setlength{\tabcolsep}{3.2pt}
  \begin{tabular}{llrrrrrrrr}
    \toprule
    Developer & Metric & Min & P5 & P25 & Median & Mean & P75 & P95 & Max \\
    \midrule
    \multirow{2}{*}{Aggregate} & Churn & 0 & 2 & 13 & 70 & 1,116.2 & 263 & 1,610 & 6,855,492 \\
    & Files & 0 & 1 & 1 & 2 & 7.1 & 4 & 14 & 20,241 \\
    \addlinespace
    \multirow{2}{*}{steipete} & Churn & 0 & 2 & 11 & 50 & 493.9 & 165 & 899 & 2,382,134 \\
    & Files & 0 & 1 & 1 & 2 & 7.6 & 5 & 17 & 20,241 \\
    \addlinespace
    \multirow{2}{*}{Dicklesworthstone} & Churn & 0 & 2 & 14 & 88 & 964.2 & 346 & 1,771.9 & 6,855,492 \\
    & Files & 0 & 1 & 1 & 2 & 5.7 & 3 & 12 & 17,647 \\
    \addlinespace
    \multirow{2}{*}{ruvnet} & Churn & 0 & 2 & 6 & 46 & 8,833.8 & 501.5 & 13,768.8 & 5,418,284 \\
    & Files & 0 & 1 & 1 & 1 & 27.5 & 5 & 55 & 9,675 \\
    \addlinespace
    \multirow{2}{*}{obra} & Churn & 0 & 3 & 23 & 81 & 469.4 & 219 & 982.2 & 141,424 \\
    & Files & 0 & 1 & 1 & 2 & 5.0 & 4 & 11 & 871 \\
    \addlinespace
    \multirow{2}{*}{philipp-spiess} & Churn & 0 & 2 & 5 & 27 & 279.7 & 159.2 & 1,312.8 & 23,037 \\
    & Files & 0 & 1 & 1 & 2 & 3.6 & 3 & 12 & 132 \\
    \addlinespace
    \multirow{2}{*}{mavam} & Churn & 0 & 2 & 10 & 36 & 642.9 & 147 & 1,128.6 & 613,247 \\
    & Files & 0 & 1 & 1 & 2 & 10.4 & 4 & 20 & 2,732 \\
    \addlinespace
    \multirow{2}{*}{teamchong} & Churn & 0 & 3 & 21 & 82 & 1,170.9 & 313 & 2,388.0 & 462,470 \\
    & Files & 0 & 1 & 1 & 2 & 6.5 & 5 & 16 & 1,469 \\
    \addlinespace
    \multirow{2}{*}{clubanderson} & Churn & 0 & 2 & 16 & 68 & 1,299.7 & 147 & 1,123 & 3,925,715 \\
    & Files & 0 & 1 & 1 & 2 & 9.2 & 4 & 14 & 19,664 \\
    \addlinespace
    \multirow{2}{*}{steveyegge} & Churn & 0 & 2 & 11 & 63 & 440.8 & 244 & 1,608.6 & 66,836 \\
    & Files & 0 & 1 & 1 & 2 & 3.3 & 3 & 10 & 259 \\
    \bottomrule
  \end{tabular}
\end{table}

\textbf{Busy days contain more commits, not larger commits.} The
developers produce a median of 7 (philipp-spiess) to 304 (Dicklesworthstone)
commits per active day, accumulating a median of 1,596 to 147,294 changed lines
per active day.
The median developer changes 12,283 lines per active day, 3.5 times the pre-agent maximum of about 3.5k lines changed per \emph{week}~\cite{zhang2024workrhythms}.
Across developers, the Spearman correlation between commits per day and total
daily churn ranges from 0.53 to 0.86, whereas the correlation with median
per-commit churn ranges only from -0.41 to 0.24. High output is therefore
associated mainly with producing more commits.

\textbf{Agent-attributed commits tend to be larger.}
\autoref{tab:rq4-attribution} details, for each developer, the share of commits carrying a harness signal together with the median churn and file count of attributed and unattributed commits.
Attributed commits have a median churn of 98 lines against 53 for
unattributed ones. Two developers are on the opposite side: ruvnet with
40 against 243 lines and clubanderson with 52 against 72, which shows that the
relation is a property of individual workflows and setups rather than of agent use as such.
Part of the difference is mechanical: touching a harness file such as \texttt{CLAUDE.md} is an attribution signal, and a commit that touches more files is more likely to touch one.

\textbf{ruvnet combines the narrowest typical commit with the heaviest tail.}
Their median commit touches a single file, the lowest value of the cohort, while
their p95 reaches 55 files and 13,769 changed lines, against at most 20 files and
2,388 lines for every other developer. Their output alternates between minimal
edits and occasional sweeping changes, a pattern that no other
developer in the cohort exhibits.
One plausible cause is automation: in the Git author dates used for RQ1, 83\% of ruvnet's commits carry a +0000 UTC offset, against under 1\% for the median developer.
This offset does not place ruvnet in the Greenwich time zone: their other commits carry North American Eastern offsets ($-$04:00 and $-$05:00, 16.7\%), and their +0000 commits follow the same hourly profile in UTC, with the same quiet hours between 07:00 and 12:00 UTC, which is night in Eastern time.
The +0000 commits thus follow the developer's own daily rhythm but come from machines set to UTC, such as servers or cloud agents, where bulk generated changes are common.

\begin{table}[tbp]
  \caption{Commit breadth and daily volume by developer. Focused commits touch at most
    five files and scattered commits touch more than ten.}
  \label{tab:rq4-breadth}
  \centering
  \scriptsize
  \setlength{\tabcolsep}{2.4pt}
  \begin{tabular}{lrrrrrrrrrrr}
    \toprule
    & & \multicolumn{2}{c}{Files} & \multicolumn{3}{c}{Top-level dir.} & \multicolumn{2}{c}{Commits (\%)} & \multicolumn{3}{c}{Daily activity} \\
    \cmidrule(lr){3-4}\cmidrule(lr){5-7}\cmidrule(lr){8-9}\cmidrule(lr){10-12}
    Developer & Commits & Med. & P95 & Med. & Mean & $>$1 (\%) & Focused & Scattered & Days & Com./day & Churn/day \\
    \midrule
    steipete & 35,089 & 2 & 17 & 1 & 1.56 & 35.0 & 78.0 & 10.0 & 173 & 188 & 41,624 \\
    Dicklesworthstone & 70,843 & 2 & 12 & 1 & 1.44 & 30.8 & 86.1 & 6.2 & 176 & 304 & 147,294 \\
    ruvnet & 5,383 & 1 & 55 & 1 & 1.51 & 24.2 & 76.4 & 13.9 & 141 & 15 & 53,654 \\
    obra & 4,419 & 2 & 11 & 1 & 1.60 & 41.3 & 84.0 & 5.7 & 144 & 20 & 4,091 \\
    philipp-spiess & 808 & 2 & 12 & 1 & 1.33 & 23.5 & 84.3 & 6.3 & 73 & 7 & 1,596 \\
    mavam & 2,685 & 2 & 20 & 1 & 1.57 & 33.5 & 80.0 & 10.9 & 152 & 13 & 3,084 \\
    teamchong & 7,204 & 2 & 16 & 1 & 1.47 & 30.6 & 79.8 & 8.7 & 141 & 31 & 22,408 \\
    clubanderson & 8,536 & 2 & 14 & 1 & 1.20 & 15.3 & 83.6 & 7.3 & 143 & 46 & 12,283 \\
    steveyegge & 9,029 & 2 & 10 & 1 & 1.26 & 16.2 & 89.0 & 4.4 & 129 & 46 & 12,096 \\
    \bottomrule
  \end{tabular}
\end{table}

\subsubsection{Evolution over time}

\begin{figure}[tbp]
  \centering
  \includegraphics[width=\linewidth]{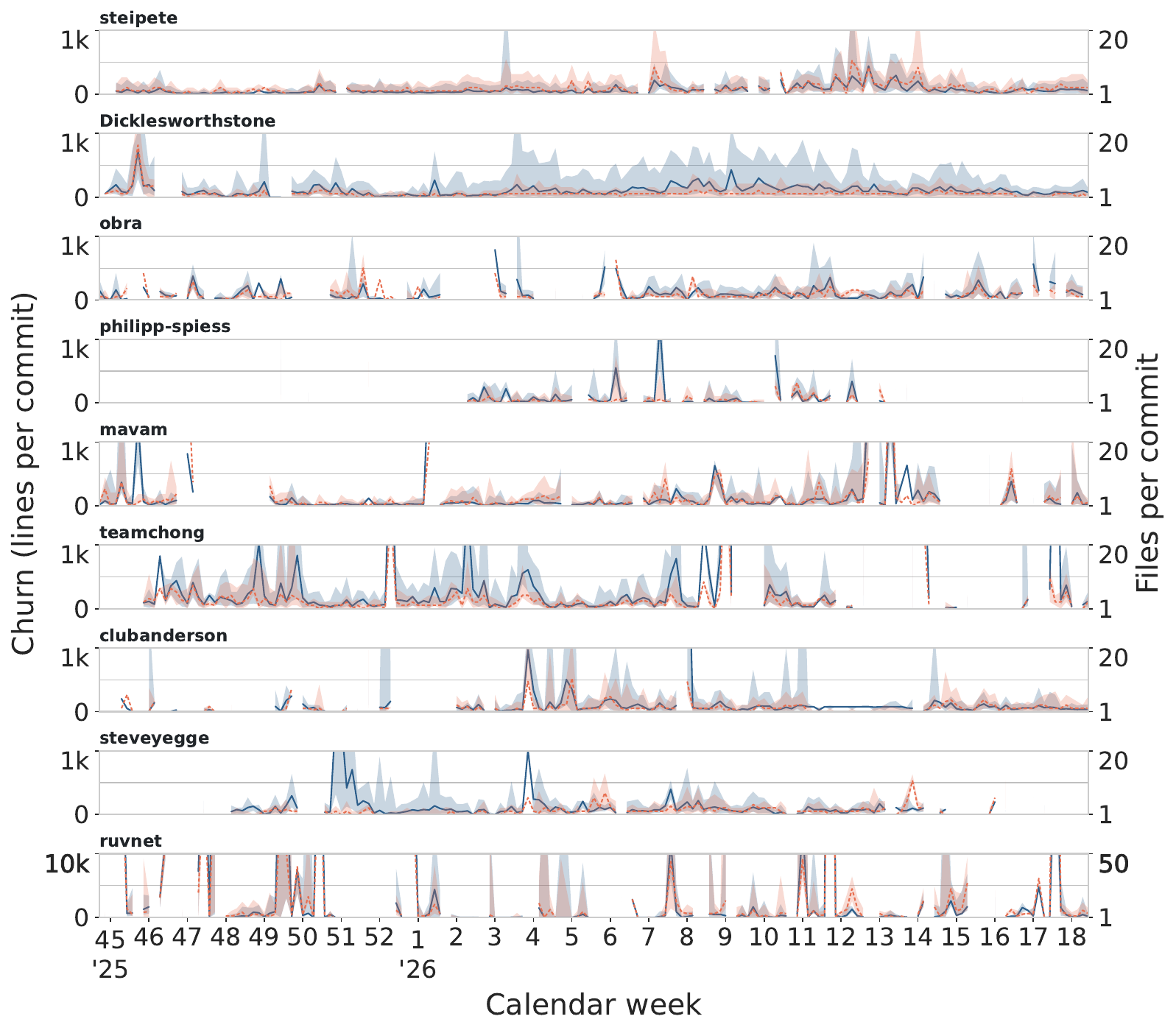}
  \caption{Daily per-commit churn (blue, solid) and file scattering (red, dashed) by developer.
  Lines are daily medians, bands span p25 to p75.
  The eight upper panels share both ranges and the time axis, anchored on the
  98th percentile of their daily medians; ruvnet is scaled separately since its
  medians sit two orders of magnitude above the cohort's.}
  \label{fig:rq4-daily-evolution}
\end{figure}

\textbf{Commit-size trajectories differ across developers.}
\autoref{fig:rq4-daily-evolution}
shows the daily distributions of both measures. From November to April, median churn rises from
20 to 60 lines for steipete, 6 to 54 for clubanderson, 66 to 104 for obra, and
39 to 62 for mavam. It falls from 410 to 194.5 for ruvnet, 150 to 100 for
teamchong, and 84 to 51 for steveyegge. There is no common monotonic trend:
some workflows move toward larger typical commits, others toward smaller ones,
and others remain comparatively stable.
Commit size is thus a property of each developer's workflow.

\textbf{Daily variation is often episodic.} Over short periods or isolated days, the median rises by an order of magnitude, such as
steveyegge in early December 2025 and mavam in late March 2026. These episodes correspond to bursts of
bulk changes and dissipate within days. The onset of agent-assisted activity is equally visible, most clearly for
philipp-spiess, whose commits begin in January 2026 and immediately settle at the
same per-commit scale as the rest of the cohort (see \autoref{sec:discussion}).

\subsubsection{What the commits touch}

\begin{figure}[tbp]
  \centering
  \includegraphics[width=\linewidth]{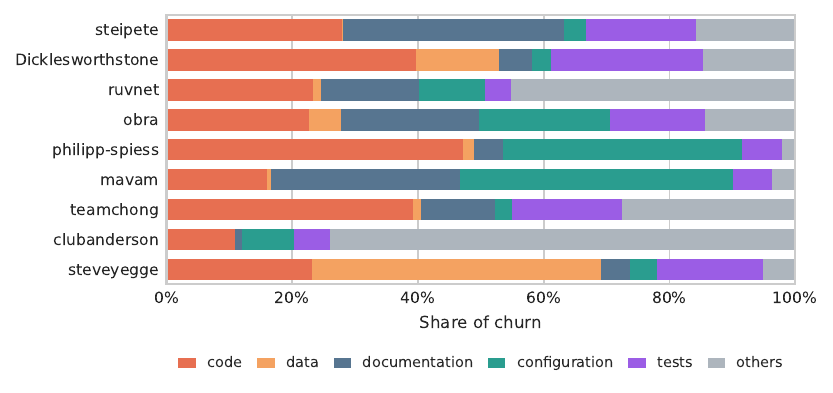}
  \caption{Share of each developer's churn by the kind of file it changes. Each
    changed file is assigned to exactly one category from its path and
    extension; \emph{others} is the residual category.}
  \label{fig:rq4-commit-categories}
\end{figure}

\textbf{Less than a third of the churn is code.}
\autoref{fig:rq4-commit-categories} shows the distribution of churn per file type and per developer. Across
the cohort, code accounts for 30.7\% of the churn, tests for 15.4\%,
documentation for 12.1\%, data for 7.3\%, and configuration for 6.4\%, while
28.2\% falls in the residual \emph{others} category. We do not infer a common
provenance for that residual category. Its largest-churn files nevertheless
provide useful qualitative examples: a vendored test matrix and an
agent-maintained memory store for ruvnet account for 3.0 and 1.7 million changed
lines across three changes each, while a bundled WebChat JavaScript file for
steipete accounts for 0.5 million changed lines across 42 changes. The
composition varies widely between developers.
Code ranges from 10.9\% (clubanderson) to 47.2\% (philipp-spiess) of churn.
Documentation reaches 35.0\% for steipete and 30.0\% for mavam, configuration
43.4\% for mavam and 38.1\% for philipp-spiess, and data 45.9\% for steveyegge.
The residual category accounts for 74.1\% of clubanderson's churn and 45.2\%
of ruvnet's.
Tests and documentation together get 27.5\% of the churn, almost as much as code (30.7\%).

\subsubsection{Revisits and rework}

\textbf{Most changes revisit recently written code.}
\autoref{tab:rq4-rework} reports the result. Between 50.8\% (mavam) and 88.1\%
(steveyegge) of all file changes revisit a file the developer had already
changed, and between 41.3\% and 76.8\% do so within seven days of the previous
change. Same-day revisits alone account for 23.9\% to 42.5\% of changes, and a
file receives 2.03 (mavam) to 8.42 (steveyegge) changes over the window. The
cohort concentrates its output on code it has just written rather than spreading
it across an ever-widening surface, which is consistent with a workflow of rapid
iteration in which an agent proposes a change, the result is exercised, and the
same file is amended shortly afterwards.

\textbf{Part of the recorded activity is agents maintaining their own state.}
Three developers commit substantial volumes of agent-maintained files, such as
in-repository issue trackers, agent memory, and agent instructions. For
steveyegge these files account for 15.4\% of file changes and 51.7\% of total
churn, for ruvnet 12.5\% and 16.4\%, and for Dicklesworthstone 8.6\% and 10.1\%;
they stay below 2\% for the remaining six developers. Agentic workflows thus
write their own coordination state into the repository, which inflates the
recorded activity of the developers who adopt them.
These files are also an attribution signal. Our detector already uses agent instruction files such as \texttt{CLAUDE.md} and Cline's memory bank (\autoref{sec:dataset-agents}), but not issue-tracker state such as the \texttt{.beads/} directory of the Beads tracker, which could extend detection to commits that carry no trailer.

\begin{table}[tbp]
  \caption{File revisit statistics by developer. A revisit is a change to a file
    the same developer had already changed earlier in the window, in the same
    repository.}
  \label{tab:rq4-rework}
  \centering
  \scriptsize
  \setlength{\tabcolsep}{4pt}
  \begin{tabular}{lrrrrrr}
    \toprule
    Developer & File changes & Distinct files & Changes/file & Revisits (\%) & $\leq$7 days (\%) & Same day (\%) \\
    \midrule
    steipete & 306,352 & 92,041 & 3.33 & 70.0 & 60.2 & 41.4 \\
    Dicklesworthstone & 401,553 & 147,506 & 2.72 & 63.3 & 51.9 & 34.5 \\
    ruvnet & 148,263 & 66,498 & 2.23 & 55.1 & 47.0 & 34.4 \\
    obra & 22,189 & 6,705 & 3.31 & 69.8 & 62.5 & 42.5 \\
    philipp-spiess & 2,943 & 1,034 & 2.85 & 64.9 & 56.2 & 28.4 \\
    mavam & 27,807 & 13,675 & 2.03 & 50.8 & 41.3 & 23.9 \\
    teamchong & 46,482 & 14,754 & 3.15 & 68.3 & 61.4 & 36.2 \\
    clubanderson & 78,906 & 31,363 & 2.52 & 60.3 & 54.1 & 40.2 \\
    steveyegge & 30,055 & 3,570 & 8.42 & 88.1 & 76.8 & 42.0 \\
    \bottomrule
  \end{tabular}
\end{table}

\begin{table}[tbp]
  \caption{Agent attribution by developer. Attributed is the share of commits
    carrying any harness signal; Author/msg.\ the share carrying an author,
    co-author, or message signal. The remaining columns report the number of
    commits of each kind with their median churn and median changed files.}
  \label{tab:rq4-attribution}
  \centering
  \scriptsize
  \setlength{\tabcolsep}{3.2pt}
  \begin{tabular}{lrrrrrrrrr}
    \toprule
    & & \multicolumn{2}{c}{Signal (\%)} & \multicolumn{3}{c}{Agent-attributed} & \multicolumn{3}{c}{Unattributed} \\
    \cmidrule(lr){3-4}\cmidrule(lr){5-7}\cmidrule(lr){8-10}
    Developer & Commits & Attributed & Author/msg. & Commits & Churn & Files & Commits & Churn & Files \\
    \midrule
    \textbf{Aggregate} & 143,996 & 48.3 & 47.1 & 69,533 & 98 & 2 & 74,463 & 53 & 2 \\
    steipete & 35,089 & 2.8 & 0.0 & 981 & 63 & 3 & 34,108 & 50 & 2 \\
    Dicklesworthstone & 70,843 & 75.0 & 74.8 & 53,120 & 112 & 2 & 17,723 & 45 & 1 \\
    ruvnet & 5,383 & 88.8 & 87.5 & 4,782 & 40 & 1 & 601 & 243 & 3 \\
    obra & 4,419 & 49.4 & 47.7 & 2,184 & 86.5 & 2 & 2,235 & 75 & 2 \\
    philipp-spiess & 808 & 4.1 & 0.2 & 33 & 64 & 2 & 775 & 27 & 2 \\
    mavam & 2,685 & 44.3 & 36.3 & 1,190 & 34 & 2 & 1,495 & 37 & 2 \\
    teamchong & 7,204 & 0.7 & 0.5 & 48 & 145 & 4 & 7,156 & 81 & 2 \\
    clubanderson & 8,536 & 28.4 & 27.5 & 2,428 & 52 & 2 & 6,108 & 72 & 1 \\
    steveyegge & 9,029 & 52.8 & 52.1 & 4,767 & 88 & 2 & 4,262 & 32 & 1 \\
    \bottomrule
  \end{tabular}
\end{table}

\begin{rqanswer}{RQ3}
The median developer's median commit changes 63 lines across all file types, three to four times the pre-agent median of 15 to 24 lines.
The median developer changes 12,283 lines per active day, 3.5 times the pre-agent maximum per week.
For research and practice on such developers, this has two implications:
1) churn no longer measures programming effort, and
2) code review must scale to larger and more commits than before.
\end{rqanswer}

\subsection{RQ4: Agentic Code Quality}
\label{sec:rq5-results}

In this section, we step back from analyzing hyperactive users, and
focus on the 55 projects they worked on (\autoref{tab:corpus-context}). We focus specifically on software quality and investigate whether heavy coding agent use degrades software quality. The 55 projects are relatively large: the median project has 11.5 KLOC at
the first observation and 91 KLOC at the last, up to 442 KLOC
(\autoref{tab:corpus-context}).

\subsubsection{Growth and density}

\begin{figure}[tbp]
\centering
\includegraphics[width=0.85\textwidth]{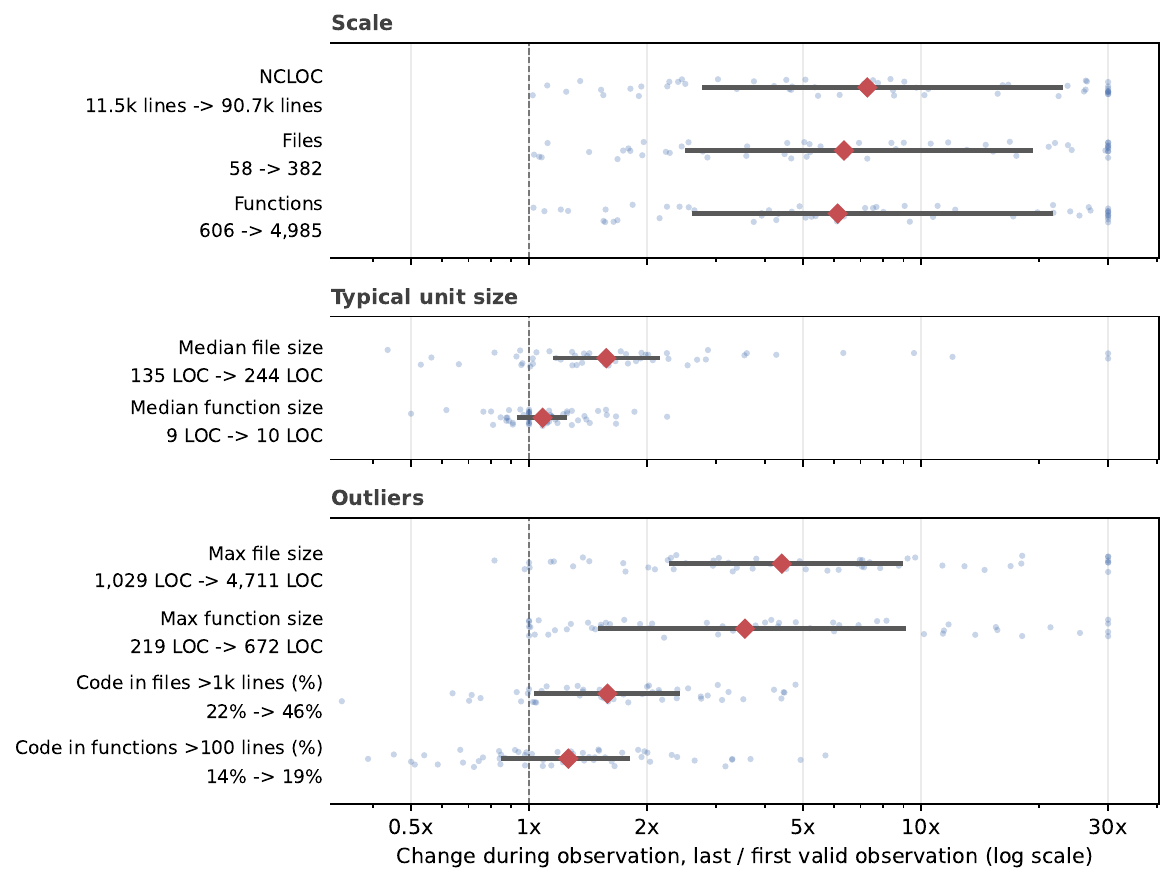}
\caption{Growth accounting for the 55 projects. Each quantity is
measured per project as the ratio of its last to its first valid
observation; points are the 55 projects (clipped at $\times 30$),
thick bars are interquartile ranges, and the red diamond is the median
across projects. Panels share the log-scale $x$ axis; the dashed line
marks $\times 1$ (no change). Row labels give the median level across
projects at the first and last observation. Level medians summarize
projects separately at each end, while the ratios are fully paired
(the same convention as Table~\ref{tab:corpus-context}). Shares of code
in large files exclude the three projects that never have a file over
1{,}000 lines.}
\label{fig:growth-accounting}
\end{figure}

\textbf{Growth measures.} We compare, for each project, its first and last valid observation (a few projects have an
empty first scan), and report the median per-project change ratio across
the corpus. Figure~\ref{fig:growth-accounting} summarizes nine
quantities in three groups.

\textbf{Growth rates -- Doubling every 33 days.}
All 55 projects grow in lines of code, in files, and in functions, at
roughly proportional rates. The median project grows $\times 7.3$ in lines, $\times 6.4$ in files and
$\times 6.1$ in functions; the interquartile ranges overlap
($[\times 2.8, \times 23]$, $[\times 2.5, \times 19]$ and
$[\times 2.6, \times 22]$ respectively). Neither files nor functions
multiply faster than code: the number of entities grows in proportion to
the code they contain.
Growth in lines spreads from $\times 1.0$ to $\times 2{,}038$.
Under a geometric model, the median growth corresponds to a doubling of size every 33 days, whereas the more than 4{,}000 systems measured by Hatton et al.~\cite{hatton2017growth} double every 42 months (Section~\ref{sec:baseline}).
Their systems are mature while ours are mostly greenfield, so this comparison gives an order of magnitude rather than a ratio.
Our selection also favors growth: a project qualifies only if it reaches 10{,}000 lines (\autoref{sec:dataset-quality}), and some start from a few hundred.

\textbf{Function growth.}
Over time, the typical function does not grow much. In the median project, the median
function is 9 lines at first observation and 10 lines
at the last ($\times 1.08$).
The largest function of the median project grows $\times 3.6$, and the largest function grows in 93\% of projects.
Large functions remain rare (functions over 100 lines are
about 2\% of all functions), but the share of function code they
contain rises from 14\% to 19\% (62\% of projects).
At the extreme of the corpus, the largest single function reaches 27{,}700 lines.
Large functions hold more of the code than before agents: in 49 Java projects, methods over 63 lines hold
10\% of method code~\cite{chowdhury2022method}, while our functions over 100 lines already hold 14\% at the first observation (Section~\ref{sec:baseline}).

\textbf{File growth.} The typical file grows from 135 to 245
lines ($\times 1.6$), rising in 84\% of projects.
The largest file of the median
project grows $\times 4.4$ (from 1{,}029 to 4{,}711 lines), and the largest file grows in 95\% of
projects. Beyond the single largest file, the share of
code in files larger than 1{,}000 lines doubles, from 22\% to 46\% of
non-comment lines, rising in 77\% of the 52 projects that ever have
such a file.
At the extreme of the corpus, the largest file reaches 129{,}000 lines.
Files are larger than before agents. The typical file at the last observation has 245 lines, against
51 to 54 lines for the median Eclipse file, and the largest file of the median project is close to the
largest of all 10{,}593 files of Eclipse~3.0 (4{,}886 lines), where only 1.13\% of the files exceed
1{,}024 lines~\cite{zhang2009eclipse}. Eclipse is a Java system and our corpus mixes languages, so this is an order of magnitude rather than a ratio.

\textbf{Density of issues.}
We first look at how many issues each line of code carries, before asking
how quality evolves as code is added. Table~\ref{tab:quality-density} reports
the median density of each metric at the first and last observation. Code
smell density barely moves, from 3.34 to 3.03 per kLoC. Technical debt density falls from 18.73 to 12.27 minutes per kLoC
(40\% of projects worse), and cognitive complexity stays roughly flat, from
97.49 to 94.35 per kLoC (45\% worse). Duplication is the outlier: the share
of duplicated lines rises from 2.50\% to 4.00\%, and 75\% of projects got
worse.

\begin{table}[tbp]
\centering
\small
\setlength{\tabcolsep}{4pt}
\begin{tabular}{@{}l r r r r r@{}}
\hline
Quality metric & $n$ & First & Last & Last/first & \% worsened \\
\hline
Tech debt/kLoC & 55 & 18.73 & 12.27 & 0.93 & 40 \\
Code smells/kLoC & 52 & 3.34 & 3.03 & 0.93 & 33 \\
Cognitive/kLoC & 55 & 97.49 & 94.35 & 0.98 & 45 \\
Duplication \% & 55 & 2.50 & 4.00 & 1.50 & 75 \\
\hline
\end{tabular}
\caption{Density of the four quality metrics, median across projects at the
first vs last observation (per kLoC; duplication as \% of lines). All 55
corpus projects contribute. The code-smells row uses the clippy-corrected
count, to which 52 projects contribute: three rust projects never had a day
where clippy could run.}
\label{tab:quality-density}
\end{table}

\subsubsection{Quality trends}

\textbf{Code smells decrease as code accumulates.} One of the four metrics
improves with the amount of code written (\autoref{tab:quality-slopes}): code
smells fall by a median of 0.24 per kLoC per doubling ($-0.71$ to $-0.08$).

\textbf{Technical debt and cognitive complexity may improve too.} Their confidence
intervals are on the negative side (\ie, improving), but reach 0 ($[-2.56, 0]$
and $[-5.73, 0]$). The number of projects we have is limited: we hypothesize
that an improving trend for both technical debt (echoing code smells) and
cognitive complexity may exist.

\begin{table}[tbp]
\centering
\small
\setlength{\tabcolsep}{4pt}
\begin{tabular}{@{}l r r r l@{}}
\hline
Quality metric & Median slope & CI & \% worse & Trend \\
\hline
Tech debt/kLoC & $-1.30$ & $[-2.56, 0]$ & 33 & no trend observed \\
Code smells/kLoC & $-0.24$ & $[-0.71, -0.08]$ & 24 & improving \\
Cognitive/kLoC & $-3.63$ & $[-5.73, 0]$ & 33 & no trend observed \\
Duplication \% & $+0.15$ & $[0, +0.63]$ & 58 & no trend observed \\
\hline
\end{tabular}
\caption{Slope estimates for four quality metrics, per doubling of code written (48 projects; 42 for code smells). Each slope is the median across projects of a
per-project Theil--Sen slope; the confidence interval is the exact
order-statistic interval for the median, with coverage of at least
95\%; \emph{\% worse} is the share of projects with a positive slope.
The \emph{Trend} column applies the rule of Section~\ref{sec:rqs}: a metric
is worsening only if its interval lies entirely above zero, improving if
entirely below, and shows no trend observed otherwise. A positive median slope
alone therefore does not imply a worsening trend, as the duplication row
illustrates.}
\label{tab:quality-slopes}
\end{table}

\textbf{No strong evidence of quality degradation.} We base our conclusion on the
confidence intervals, not only on the sign of the medians (\autoref{tab:quality-slopes}).
We detect no worsening trend, three of the four intervals reach zero.
One metric improves, code smells by 0.24 per kLoC per doubling of code written, and the
remaining three estimates have intervals that include zero.
The four metrics cover three constructs: maintainability issues (technical debt is SonarQube's remediation effort for its code smells), control-flow complexity (cognitive complexity), and duplication.
We therefore find no
strong evidence that the rapid, agent-driven construction of these projects
degrades their per-line quality, and some evidence of improvement as code
accumulates.

\textbf{Duplication is the only metric that leans towards degradation.}
It is the only metric where both the median slope ($+0.15$ per doubling) and a majority of projects (58\%) point towards worsening, and its interval reaches up to $+0.63$.
Duplication and the growth of the largest files (\autoref{fig:growth-accounting})
are properties of the codebase as a whole, which file-local metrics do not
capture; studying and managing them in agent-produced codebases calls is an important avenue of future research.

\begin{rqanswer}{RQ4}
The median project doubles its code every 33 days, against every 42 months for mature pre-agent systems.
We detect no worsening of any quality metric as code accumulates.
Duplication is the only metric that leans towards degradation, worsening in 58\% of projects.
There is a need for research about managing architecture and duplication in agent-produced code bases.
\end{rqanswer}

\section{Discussion}
\label{sec:discussion}

\subsection{Developer comments.}
\label{sec:confirmation}
To further validate our findings, we reached out to all nine developers, receiving a response from seven of them (Dicklesworthstone, steipete, steveyegge, clubanderson, teamchong, ruvnet, and obra). All of them confirmed that they make extensive use of coding agents; several even disclosed that they no longer write any code manually.
When it comes to the correctness of the specific agent harness attribution, the developers confirm that most harnesses do not disclose themselves by default (aside from Claude Code), and an absence of agent harness indicators should not lead to the conclusion that code was written manually.
Specifically, Dicklesworthstone mentioned that the implementation is split roughly 50/50 between Claude Code and Codex, but Claude Code aggregates and commits changes, while most code is produced with Codex. Claude Code signals therefore describe their commit workflow rather than overall harness use.

Some of the developers also use specific agent harnesses for orchestrating and committing, while other harnesses were used for the actual implementation work. 
Developer teamchong disclosed that they deliberately turned off the commit attribution in Claude Code, which is the agent harness they use "almost exclusively."
Dicklesworthstone additionally mentioned that they regularly used Google's Antigravity harness with a Gemini model for code review, but never for implementation work, corroborating the task-specific harness selection we observed.

\subsection{Threats to Validity}

\subsubsection{Construct validity}
\label{sec:threats-construct}
\textbf{Detection instrument.} Cohort selection also relies on expert judgment (\autoref{sec:dataset-identification}), but harness attribution relies on commit-level traces only: author fields and trailers, message patterns, and harness-specific files (\autoref{sec:dataset-agents}). We do not see harnesses that leave no trace in a commit. Some developers turn off these signals (teamchong), or use harnesses that leave none by default (\autoref{sec:confirmation}). Our method does not attribute their commits to any harness, and so underestimates the adoption of coding agents.

\textbf{Comparison with baselines.} The baseline figures do not align perfectly with the metrics employed in this study. Repository switching is categorized as ``project'' switches in the baseline, which explicitly excludes transitions between different repositories owned by the same user, the primary behavior observed among our participants. The working-hours comparison is measured per project over multi-contributor teams rather than per developer; since a project's window is coarser than a contributor's, this could work against our claim. Counting repositories rather than projects inflates our side of the comparison, since the baseline merges the repositories of one owner that our developers switch between; our per-day ratio is therefore an upper bound. Our weekly count of active repositories pushes the other way, as we require at least two commits in a repository in a week where Vasilescu et al.~\cite{Vasilescu2016sky} do not.

\textbf{Local commit times.} We recover an author's local clock from the UTC offset in the Git author date, but a $+00{:}00$ offset is also what servers and cloud agents write, so for those commits the local hour is unknown and the hourly curves inherit that uncertainty. This is severe for \texttt{ruvnet}, whose commits carry a $+00{:}00$ offset in 83\% of cases, so their rhythm is the weakest evidence in RQ1. Their $+00{:}00$ commits follow the same hourly profile in UTC as their commits with an Eastern-time offset (\autoref{sec:rq4-results}), so their local hours are shifted by four to five hours rather than lost.

\textbf{Code quality measures.} In RQ4, we quantify ``quality'' with four static-analysis measures; the conclusions concern the measures, not quality in any broader sense. In particular, these measures of quality are very local: they are computed within individual files and functions, and none of them describes how the codebase is organized as a whole. Higher-level measures of quality (such as architectural quality) may markedly differ. The measures are densities per thousand lines, so fast-growing generated, test, or boilerplate code can dilute them.

\subsubsection{Internal validity}

\textbf{Repository enumeration.} We enumerate a developer's repositories from a 90-day lookback evaluated at collection time, refreshed per collection month, and each enumeration query returns at most 100 repositories, which we did not paginate. Both limits drop commits: a repository active inside the observation window but idle in the lookback is not enumerated, and the cap of 100 repositories drops repositories for the two developers who reach it, \textbf{Dicklesworthstone} and \textbf{clubanderson}. Their breadth measures are censored, and so is the list from which the 55 projects of RQ4 are drawn. Coverage is therefore biased toward recently active repositories and potentially describes lower bounds for some developers.

\textbf{External confounds.} We observe changes in commit frequency and in behavior over the period. It is possible that outside events, not the agents, cause these changes. This design does not separate these causes. Movement of work out of the observable corpus is one such confound and is not a change of pace: \texttt{steveyegge} peaks at 3,473 commits in December 2025 and then declines as they move their main project to a private repository (\autoref{sec:dataset-profiles}), so their later months measure what remains publicly observable rather than their activity. A declining series therefore does not by itself show that a developer slowed down.

\textbf{Clippy coverage.} We had to run Clippy manually due to technical limitations. This relies on compiling the project and its dependencies: we did not succeed for all projects and all snapshots as their build was difficult to automate (e.g. they required specific dependencies). As a consequence, we have a smaller set of projects when we measure code smells.

\textbf{Rate limits.} GitHub API rate limits forced us to sample the data of two developers. These developers are Dicklesworthstone and ruvnet, the two with the highest volumes. For them, we switched to daily totals, and 4,481 commits lack full metadata.

\textbf{Daily totals.} Daily totals count commits but do not give per-commit detail. The daily totals do not include all commits. Analyses that need file-level detail do not use these totals.

\textbf{Slope estimates.} Each project's code quality slopes are estimates, with a degree of imprecision. The study does not rely on any single estimate: for each metric, it draws conclusions only from the collection of slopes, which mitigates this imprecision at the group level.

\subsubsection{External validity}
\textbf{Selection bias.} The cohort is not a random sample. It is a purposefully chosen to be hyperactive developers; in other words, outliers. The study has selection bias because of this. The findings are meant to hold for hyperactive AI-augmented developers, not to average developers.

\textbf{Single observation window.} The observation covers a single period of eight months, September 2025 to April 2026, in a fast moving field. Activity rhythms differ between months, so one period does not show all rhythms. We do not know the long-term rhythms from this period.

\textbf{Quality during construction only.} RQ4 measures quality as code accumulates, over a median observation span of 96 days, while most projects are still growing. It does not measure whether a codebase erodes after construction ends. Few projects were observed long enough after their growth slowed to answer this question.

\textbf{Early-adoption period.} The period is an early-adoption period for coding agents in general. Most developers started to use agents only recently. Dehavior after 2026 will differ from the behavior in this period. The value of our study is to capture the characteristics of this unique period.

\subsection{Implications for harness developers}

\textbf{Fragmented attribution.} Harness attribution provides a strong and easily detectable signal of coding agent adoption, yet this signal remains fragmented and non-comparable across different tools. Harness developers should carefully engineer their attribution strategy.

\textbf{Last-mile visibility.} The visibility of individual harness action is skewed toward the "last mile" of the workflow (coding); tools used heavily for implementation but not for final commits remain hidden. Harness developers may consider different attributions dependencing on the kind of task being performed (design, coding, testing, code review).

\textbf{Commit message conventions.} The lack of standardization applies to commit messages themselves, where we observe strong discrepancies in adherence to the conventional commit specification and message structure. They are interesting signals for attribution.

\subsection{Implications for AI\&SE researchers}

\textbf{Signals beyond disclosure.} Our findings highlight a significant visibility gap in current research approaches: because heuristics often fail to capture a large portion of agent-driven work, researchers should move away from solely relying on deliberate harness disclosure in favor of signals that do not depend on disclosure, such as, when available, public interaction logs which some of the developers mentioned they record.

\textbf{Multi-harness workflows.} Multi-harness workflows further obscure the data: they are often condensed into uniform commits that mask the actual distribution of tools used during implementation. It is an interesting, little researched area.

\textbf{Commits as agent output.} The per-commit scale of philipp-spiess matches the cohort's from their first agent-assisted commit (RQ3), and the median commit stays at one or two files at every volume. This indicates that these developers let their agents commit by default, and rarely bundle changes into one commit themselves. Researchers should then read a commit as a unit of agent work: commit counts measure the agent's commit policy, and effort is better compared in lines or sessions.

\textbf{A leading indicator?} As we established above, the cohort is well outside historical norms: every developer exceeds the most prolific pre-agent developers, and the median developer averages 51 commits per active day, almost eight times the highest pre-agent prolific rate of 6.5 commits per working day (Section~\ref{sec:baseline}). 
Even the least active developer, averaging 10 commits per active day, exceeds that rate, and six of the nine exceed GitClear's 99th percentile of senior developers at 29.9 commits per working day. At the time of writing, these developers are clearly representative of hyperactive developers, as well as extreme outliers from the average developer. However, the usage of coding agents has taken off extremely quickly, so it is impossible to predict whether these developers will remain outliers, or whether they are early adopters.
If the latter holds, these nine developers are a leading indicator of where software development is heading.

\section{Related Work}
\label{sec:related}

\textbf{Adoption of coding agents at scale.}
Mining studies measure how far coding agents have spread in open source.
Robbes et al.~\cite{Robbes2026} conduct the first large-scale study of coding agent adoption on GitHub. They detect agent-assisted commits in 15.85\% to 22.60\% of 129k projects, and find that these commits are larger than other commits and more often add features or fix bugs.
Their \texttt{agent-mining} heuristics are the detection instrument of our study (Section~\ref{sec:dataset-agents}).
Xu et al.~\cite{Xu2026} measure LLM-induced shifts in coding style, complexity, and maintainability across more than 20k repositories linked to arXiv papers.
Both studies count projects, while we follow individual developers, which is how we observe that the detection heuristics miss a substantial share of agent-driven work (Section~\ref{sec:rq2-results}).

\textbf{Provenance of LLM-generated code.}
Yu et al.~\cite{Yu2024} collect 696 snippets of self-admitted LLM-generated code from 229 GitHub projects in five languages, and characterize how developers disclose this provenance.
Our developer outreach (Section~\ref{sec:discussion}) shows that most harnesses do not emit such signals by default, and that developers deliberately turn them off.

\textbf{Agent-authored pull requests.}
A second line of work studies the pull requests opened by agents.
Alam et al.~\cite{Alam2026} analyze 8,106 fix-related pull requests from five AI coding agents in the AIDev dataset, and investigate why agent-involved pull requests remain unmerged.
Ogenrwot and Businge~\cite{ogenrwot2026ai} use the same dataset to compare how agentic and human pull requests modify code.
In these studies, the unit of analysis is the pull request and its author is the agent; in ours, the unit is the developer who directs agents across many repositories.

\textbf{Velocity and quality under AI assistance.}
He et al.~\cite{he2025speed} find that adopting Cursor in open-source projects increases short-term velocity together with long-term complexity.
Stray et al.~\cite{stray2026copilot} follow 39 developers of one public-sector company over two years, with and without GitHub Copilot.
Our RQ4 revisits the quality question on projects built almost entirely by agents, and finds no strong evidence of quality degradation.

\section{Conclusion}
\label{sec:conclusion}

We have presented the first longitudinal, commit-level study of hyperactive AI-augmented developers on GitHub, covering 146,587 commits by nine developers across 443 repositories from September 2025 to April 2026. We studied code growth and quality for 55 of those projects authored by these hyperactive developers.

We find that these developers are very much outside the norm: their activity dwarfs that of typical developers, be it in terms of commit frequency, commit size, or number of repositories worked on. Some projects grow very quickly, reaching tens or hundreds of thousands of lines of code in a few months.
We find evidence that mechanisms to indicate the presence of agents are imperfect: some developers confirmed not writing code manually, despite leaving no visible traces at the commit level.

Despite this very high level of activity, we find no strong evidence of degradation at the commit (commits remain focused despite their size) or code level (we detect no worsening of any per-line quality metric as projects grow, and code smells improve), although outliers exist. 
Future work will expand the cohort and further characterize the ever-changing practices of agentic coding, which has yet to settle.

\section*{Statements and Declarations}

\paragraph{Funding.} No funding was received for conducting this study.

\paragraph{Ethics approval and consent.} The study analyzes public commit metadata of public GitHub repositories. The developers we contacted (\autoref{sec:confirmation}) were informed of the study and consented to the use of their comments in this article.

\paragraph{Use of generative AI.} Generative AI has been used to prepare this paper.

\paragraph{Data and code availability.} The dataset, the collection and analysis scripts, the per-developer analysis notes and the documented false positives are archived on Zenodo at \datasetURL~\citep{dataset2026zenodo} and developed at \url{https://github.com/labri-progress/what-are-they-doing}.

\bibliographystyle{spbasic}
\bibliography{references}

\end{document}